\documentclass[11pt]{article}

\usepackage[margin=.8in,letterpaper]{geometry}
\usepackage{aas_macros,amsmath,amssymb,graphicx,booktabs,multirow}
\usepackage[affil-it]{authblk}
\usepackage{caption}
\usepackage[section]{placeins}
\usepackage{indentfirst}
\usepackage[numbers,square,comma,sort&compress,merge]{natbib}
\usepackage{xcolor}
\usepackage[normalem]{ulem}

\usepackage[pdfversion=1.7]{hyperref}
\hypersetup{pageanchor=false}

\numberwithin{equation}{section}
\AddToHook{cmd/subsection/before}{\FloatBarrier}
\AddToHook{cmd/subsubsection/before}{\FloatBarrier}

\newcommand{\dd}{\mathrm{d}}
\newcommand{\Neq}{N_{\rm eq}}
\newcommand{\Nloc}{N_{\rm loc}}
\newcommand{\Oone}{O_0^{1+}}
\newcommand{\Czero}{C_0^{2+}}
\newcommand{\Cone}{C_1^{3+}}
\newcommand{\Cthree}{C_3^{3+}}
\title{\bfseries Tracing chaotic lensing in rotating boson star images with fundamental photon orbits}
\author[1]{Zijun Zhong}
\author[1,2]{Jinchi Liu}
\author[3,4,5,6]{Zhen-Ming Xu}
\author[1,7]{Minyong Guo\thanks{Corresponding author: \href{mailto:minyongguo@bnu.edu.cn}{minyongguo@bnu.edu.cn}}}
\affil[1]{School of Physics and Astronomy, Beijing Normal University, Beijing 100875, P. R. China}
\affil[2]{School of Physics, Peking University, No.5 Yiheyuan Rd, Beijing 100871, People's Republic of China}
\affil[3]{School of Physics, Northwest University, Xi’an 710127, China}
\affil[4]{Peng Huanwu Center for Fundamental Theory, Xi’an 710127, China}
\affil[5]{Shaanxi Key Laboratory for Theoretical Physics Frontiers, Xi’an 710127, China}
\affil[6]{Fundamental Discipline Research Center for Quantum Science and technology of Shaanxi Province, China}
\affil[7]{Key Laboratory of Multiscale Spin Physics (Beijing Normal University), Ministry of Education, Beijing, 100875, China}
\date{}
\begin{document}
\maketitle

\begin{abstract}
We trace the fine chaotic structure in thin-disk images of rotating boson stars (RBSs) to distinct branches of unstable fundamental photon orbits (FPOs). For one of the more compact configurations in our sample, we identify several FPO families using an equatorial Poincaré return map. On the observer’s screen, rays approaching one unstable branch trace the outer boundary of the chaotic region and the boundaries of internal chaotic islands. Because this branch connects to an unstable equatorial light ring, these chaotic structures arise only in configurations with equatorial light rings. Other unstable FPOs map to the interior of the chaotic region, where some coincide with local peaks in the equatorial crossing count and others mark internal band edges. From the orbital instability and its mapping to the screen, we derive a semianalytic estimate for the width over which rays make more than \(N_\ast\) equatorial crossings near an FPO, finding that this width decreases exponentially with \(N_\ast\). For images scaled to M87*, a \(20\,\mu\mathrm{as}\) Gaussian beam smooths out the fine structure, leaving brighter centers in the RBS images than in their spin-matched Kerr counterparts.
\end{abstract}

\newpage
\baselineskip 18pt
\section{Introduction}\label{sec:intro}

The Event Horizon Telescope (EHT) has resolved ringlike emission around M87* and around Sgr~A* at the Galactic center~\cite{theeventhorizontelescopecollaborationFirstM87Event2019,collaborationFirstSagittariusEvent2022}. Observations of M87* have also revealed accretion structure on larger scales~\cite{luRinglikeAccretionStructure2023}. High-angular-resolution observations and advances in gravitational-wave astronomy allow us to probe strong gravity near compact objects on different scales. The LIGO, Virgo, and KAGRA collaborations use gravitational waves to study the dynamics of compact binaries~\cite{theligoscientificcollaborationObservationGravitationalWaves2016,theligoscientificcollaborationGWTC3CompactBinary2023}, while the GRAVITY instrument at the Very Large Telescope Interferometer tracks the orbital motion of flaring emission near Sgr~A* through near-infrared astrometry and polarimetry~\cite{thegravitycollaborationModelingOrbitalMotion2020,thegravitycollaborationPolarimetryAstrometryNIR2023}. Existing results, from gravitational-wave tests of general relativity~\cite{LIGOScientific:2021sio} and EHT imaging analyses~\cite{theeventhorizontelescopecollaborationFirstM87Shadow2019,theeventhorizontelescopecollaborationFirstM87Physical2019,collaborationFirstSagittariusEvent2022} to flare models in Schwarzschild and Kerr spacetimes~\cite{gravityDetectionOrbitalMotions2018}, are consistent with a black hole interpretation. However, these observations alone still allow other interpretations of the nature of the central objects.

Some exotic compact objects share observable features with black holes, motivating the search for signals that distinguish them~\cite{Cardoso:2019rvt}. In gravitational-wave studies, a head-on collision of two Proca stars at zero impact parameter has been proposed as an alternative explanation for GW190521, illustrating that different models can produce waveforms consistent with this short-duration signal~\cite{CalderonBustillo:2020fyi}. In imaging, given suitable accretion models, horizonless boson and Proca stars can also produce bright rings and central brightness depressions~\cite{herdeiroImitationGameProca2021,rosaShadowsBosonProca2022}. For a hot spot orbiting a transparent horizonless object, rays that pass through the interior can form additional images~\cite{rosaObservationalSignaturesHot2022}. Wormhole images can also resemble black hole images, although some configurations produce additional bright rings~\cite{guerreroLightRingImages2022,Wu:2025nwb}. Observers may also receive radiation from the other side of the throat~\cite{delijskiPolarizedImageEquatorial2022}. These examples show that reproducing some black-hole-like observational features leaves the existence of an event horizon undetermined.

Theories of bosonic fields coupled to gravity provide a common framework for studying horizonless boson stars and black holes with scalar or vector hair~\cite{visinelliBosonStarsOscillatons2021,herdeiroConstructionPhysicalProperties2015,sengoKerrBlackHoles2023}. Chaotic lensing can occur in the strong-field regions of both rotating boson stars (RBSs) and Kerr black holes with scalar hair. Scalar hair can also alter the shape of the black hole shadow~\cite{cunhaChaoticLensingBoson2016,cunhaShadowsKerrBlack2015}. In Kerr black holes with Proca hair, two unstable branches of fundamental photon orbits (FPOs) trace separate segments of the shadow boundary that meet at a cusp~\cite{cunhaFundamentalPhotonOrbits2017}. The invariant manifolds of periodic photon orbits can also explain the shadow contours and lensing patterns of hairy black holes~\cite{Grover:2017mhm}. In addition to the spacetime geometry, the distribution of emitting matter also shapes the image. General relativistic magnetohydrodynamic simulations of accretion onto nonrotating boson stars show that matter can accumulate inside the star and that the polar regions lack the strongly magnetized funnel typical of black hole accretion flows~\cite{olivaresHowTellAccreting2020}. An alternative approach prescribes the disk emissivity and uses the range of existence and stability of equatorial circular geodesics to construct the disk model~\cite{delgadoEquatorialTimelike2022}. Imaging studies have characterized the intensity and polarization of emission around Kerr black holes with scalar hair~\cite{vincentAstrophysicalImagingKerr2016,deliyskiPolarizedEquatorialEmission2026}. For spherically symmetric boson stars, images of hot spots and accretion disks show additional lensed images and central brightness depressions~\cite{rosaImagingCompactBoson2023,heObservationImageSoliton2025}. The polarization signatures of thin disks around these stars have also been studied~\cite{zengPolarizationImagesSolitonic2025}. Beyond comparisons of image morphology, recent studies have used statistical fits to GRAVITY measurements of the centroid motion of near-infrared flares from Sgr~A* to constrain the parameters of these boson star models and test whether the data can distinguish them from a Schwarzschild black hole~\cite{Wang:2026teu,Wang:2026hub}. For rotating boson stars, an optically thin torus can produce a bright ring and a central dark region resembling those in Kerr images~\cite{vincentImagingBosonStar2016}. Images of ultracompact rotating solitonic boson stars surrounded by geometrically thin disks with the Gralla, Lupsasca, and Marrone (GLM) emissivity profile also exhibit incomplete photon rings~\cite{staelensRayTracingUltracompact2026}.

Given that unstable FPOs can trace the shadow boundaries of both ordinary and hairy black holes, a natural question is whether unstable FPOs can likewise characterize the boundaries of chaotic regions and their internal fine structure in the spacetimes of horizonless rotating boson stars. Therefore, in this work, we aim to investigate the orbital dynamical origin and observational signatures of chaotic structures in thin-disk images of RBSs. To this end, we first identify chaotic structures by comparing intensity maps with maps of the number of equatorial crossings along each ray. We construct an equatorial Poincaré section, identify FPO families by searching for periodic points of the return map, and analyze their stability by linearizing the map. We then match rays on the observer's screen to unstable FPOs. We find that a single FPO branch connected to the unstable equatorial light ring traces both the outer boundary of the chaotic region and the boundaries of several islands within it. To quantify how different FPOs appear in the images, we introduce an effective screen width and derive a semianalytic estimate for it. We also examine how disk emissivity, viewing inclination, and finite angular resolution affect the visibility of these chaotic structures.

The remainder of this paper is organized as follows. In Sec.~\ref{sec:model}, we first introduce the RBS sample used for imaging and two thin-disk emissivity prescriptions based on the properties of equatorial circular orbits. We then identify chaotic structures in the thin-disk images by comparing intensity and equatorial crossing-count maps in Sec.~\ref{sec:chaos}. To relate these structures to photon dynamics, we analyze the FPO families and their stability in Sec.~\ref{sec:fpos}, identify the branches associated with the outer boundary, internal islands, and bands of the chaotic region, and derive an expression for the effective screen width. Building on these results, we compare images for different emissivity prescriptions and viewing inclinations in Sec.~\ref{sec:appearance} and examine how finite angular resolution affects the central brightness. Finally, we discuss and summarize our main results in Sec.~\ref{sec:conclusion}. Appendix~\ref{app:background} describes the construction of the background solutions, their global quantities, and the criteria for equatorial circular orbits, while Appendix~\ref{app:matching} details the numerical search for periodic orbits, the screen-matching procedure, and the error checks. Throughout, we use geometrized units $G=c=1$ and metric signature $(-,+,+,+)$.

\section{Rotating boson stars and thin-disk models}\label{sec:model}

\subsection{Imaging sample and equatorial orbits}

\begingroup\emergencystretch=2em
We consider RBSs formed by a free massive complex scalar field minimally coupled to gravity~\cite{grandclementModelsRotatingBoson2014,herdeiroConstructionPhysicalProperties2015}. In quasi-isotropic coordinates $(t,r,\theta,\varphi)$, we use the ansatz
\begin{align}
 \dd s^2 &=-f\,\dd t^2+\frac{g}{f}\left[h(\dd r^2+r^2\dd\theta^2)
                 +r^2\sin^2\theta(\dd\varphi-W\dd t)^2\right],\label{eq:metric}\\
 \Phi &=\phi(r,\theta)e^{i(k\varphi-\omega t)} .\label{eq:field}
\end{align}
\endgroup
The metric functions $f,g,h,W$ depend only on $r,\theta$. The scalar field has mass $\mu$, frequency $\omega$, and azimuthal quantum number $k$. We use solutions that are regular at the center, asymptotically flat, and symmetric under reflection across the equatorial plane. Table~\ref{tab:sample} lists the eight configurations used for imaging. For a given $k$, the same frequency can occur on different branches of the mass-frequency curve. We label each configuration by its dimensionless frequency $\omega_k^{(b)}/\mu$, where $k$ is the azimuthal quantum number and $(b)$ is the branch index. The dimensionless spin is $\chi=J/M^2$, where $M$ and $J$ are the ADM mass and angular momentum. To characterize the size of a boson star, which has no sharp surface, we use the equatorial circumferential radius $R_{99}$ of the constant-coordinate-radius surface enclosing $99\%$ of the Komar mass. Throughout, $r/M$ denotes the quasi-isotropic coordinate radius in units of $M$. Appendix~\ref{app:background} describes the background solutions and mass integrals.

\begin{table*}[!ht]\centering
\caption{Rotating boson star configurations used for imaging. The radius $r_{\rm ICO}$ is the inner limit for the existence of equatorial timelike circular orbits. The radii $r^-_{\rm LR,s}$ and $r^-_{\rm LR,u}$ denote the radially stable and unstable retrograde equatorial light rings, respectively. A dash indicates that the corresponding light ring was not found within $10^{-3}\leq r/M\leq22$. The last column indicates whether an ergoregion ($g_{tt}>0$) is present in the equatorial plane.}\label{tab:sample}
\small\renewcommand{\arraystretch}{1.15}
\begin{tabular*}{\textwidth}{@{\extracolsep{\fill}}cccccccccc@{}}
\toprule
Configuration & $\omega/\mu$ & $M\mu$ & $J\mu^2$ & $\chi$ & $R_{99}/M$ & $r_{\rm ICO}/M$ & $r^-_{\rm LR,s}/M$ & $r^-_{\rm LR,u}/M$ & Ergoregion\\
\midrule
\multirow{2}{*}{$\omega_1^{(1)}/\mu$} & 0.6600 & 1.162 & 1.160 & 0.8590 & 3.538 & 0.4523 & 0.6951 & 2.902 & No\\
                                 & 0.6456 & 1.043 & 0.9770 & 0.8980 & 3.102 & 0.3235 & 0.4460 & 2.916 & Yes\\
\midrule
\multirow{2}{*}{$\omega_1^{(2)}/\mu$} & 0.6600 & 0.9207 & 0.7889 & 0.9306 & 2.845 & 0.2300 & 0.2957 & 2.936 & Yes\\
                                 & 0.8000 & 0.6688 & 0.4357 & 0.9741 & 2.708 & 0.1013 & 0.1200 & 2.970 & Yes\\
\midrule
\multirow{4}{*}{$\omega_3^{(1)}/\mu$} & 0.9000 & 2.076 & 6.429 & 1.491 & 12.13 & 5.210 & --- & --- & No\\
                                 & 0.8000 & 2.705 & 8.640 & 1.181 & 5.948 & 2.281 & --- & --- & No\\
                                 & 0.6600 & 3.175 & 10.57 & 1.049 & 3.369 & 1.003 & 1.170 & 3.230 & No\\
                                 & 0.5500 & 3.401 & 11.71 & 1.012 & 2.484 & 0.4863 & 0.5288 & 3.043 & Yes\\
\bottomrule
\end{tabular*}
\end{table*}

Two types of equatorial circular orbit directly affect the following analysis. The first type consists of timelike circular orbits. The radius $r_{\rm ICO}$ of the innermost circular orbit (ICO) sets how far inward the circular orbital velocity of the disk fluid can be extended. The prograde branch reaches this radius in all configurations in the sample, with intervals of radial instability farther out in some cases. The second type consists of equatorial circular null geodesics, or light rings. All four $k=1$ configurations have a pair of retrograde light rings, with the inner one radially stable and the outer one radially unstable. For $k=3$, this pair appears only in the two more compact configurations listed in the table. Appendix~\ref{app:orbits} gives the criteria for the existence and stability of circular orbits. We also use light rings to identify FPO branches that approach them in the equatorial limit.

\subsection{Two emissivity prescriptions and screen intensity}\label{sec:disk-emission}

\begin{figure}[!ht]
    \centering
    \includegraphics[width=\linewidth]{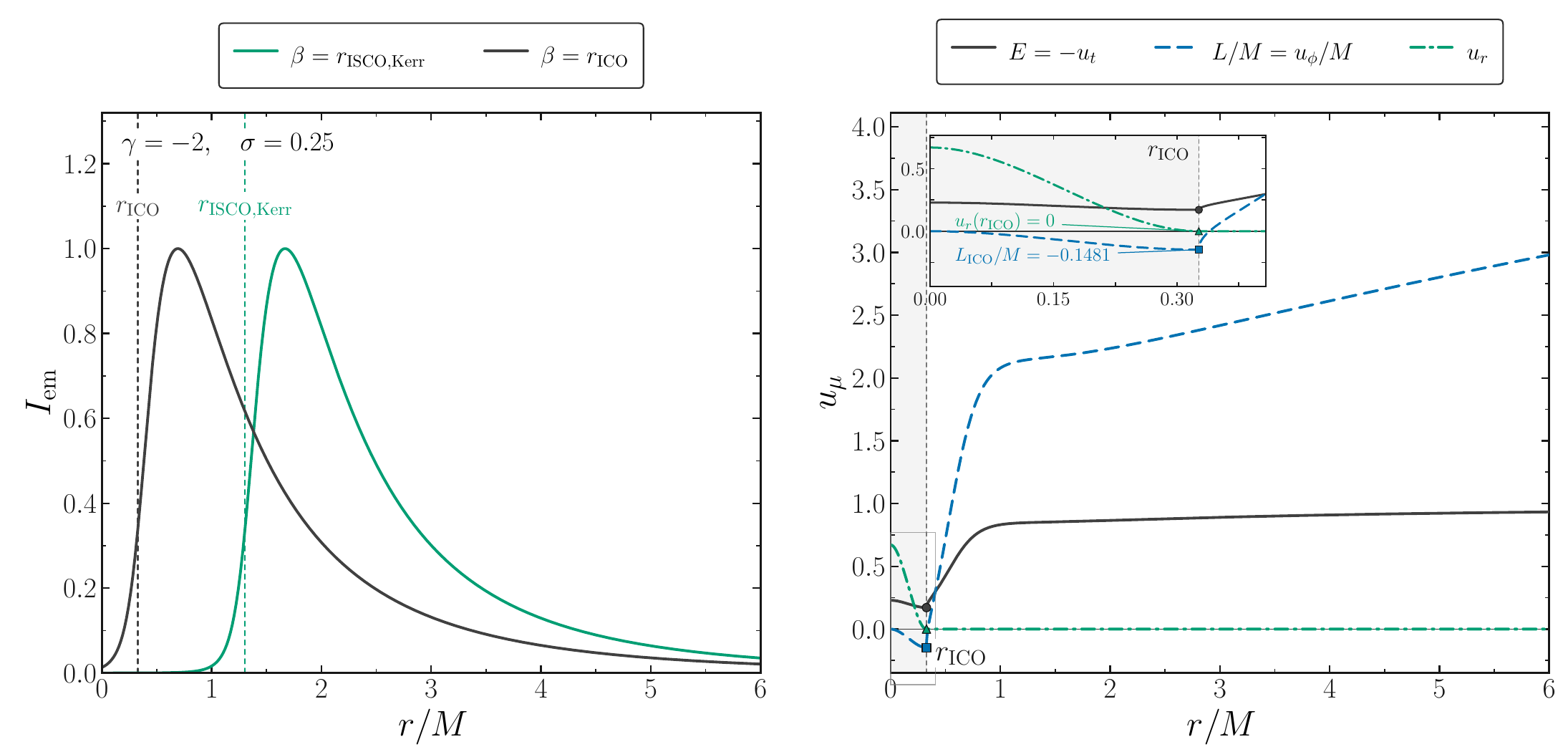}
    \caption{Disk emissivity and fluid velocity for the critical configuration. In the left panel, the black curve uses $\beta=r_{\rm ICO}$ the green curve uses $\beta=r_{\rm ISCO,Kerr}$, and the vertical dashed lines in the corresponding colors mark $\beta$. In the right panel, the solid, dashed, and dash-dotted curves show the specific energy $E=-u_t$, the specific angular momentum in units of $M$, $L/M=u_\varphi/M$, and the covariant radial component of the four-velocity $u_r$, respectively. The inset enlarges the transition at the ICO.}
    \label{fig:glm}
\end{figure}

In this subsection, we use the critical configuration $\omega_1^{(1)}/\mu=0.6456$, near the frequency turning point on the first $k=1$ branch, as an example to specify the radial disk emissivity and fluid velocity field. We adopt a geometrically and optically thin equatorial disk and neglect absorption. To control the emission contributed by gas at different radii, we use the GLM radial emissivity profile~\cite{grallaShapeBlackHole2020}
\begin{equation}
 I_{\rm em}(r)=\mathcal N\,
 \frac{\exp\!\left[-\tfrac12\left(\gamma+\operatorname{arsinh}\!\frac{r-\beta}{\sigma}\right)^2\right]}
      {\sqrt{(r-\beta)^2+\sigma^2}} .\label{eq:glm}
\end{equation}
We fix $\gamma=-2$ and $\sigma=0.25M$ and choose $\mathcal N$ so that the peak equals $1$. The parameter $\beta$ sets the location of the emission, with the emission peak outside $\beta$ and the radial profile extending smoothly inward. The first prescription sets $\beta=r_{\rm ISCO,Kerr}$, the radius of the prograde innermost stable circular orbit (ISCO) of the spin-matched Kerr black hole. After converting this radius to quasi-isotropic coordinates, we use the same radial emissivity for the critical configuration and its Kerr counterpart. The second prescription takes $\beta=r_{\rm ICO}$, so the boson star's own innermost circular orbit (ICO) sets the location of the emission. The left panel of Fig.~\ref{fig:glm} shows both profiles. Since $r_{\rm ICO}<r_{\rm ISCO,Kerr}$ for the critical configuration, the emission peak lies closer to the stellar center when $\beta=r_{\rm ICO}$.

The two emissivity prescriptions use the same disk velocity field for the critical configuration. At $r\geq r_{\rm ICO}$, the gas follows prograde equatorial circular geodesics, with four-velocity components $u^r=u^\theta=0$ and $u^\varphi=\Omega^*_+ u^t$, where $\Omega^*_+$ is the prograde circular angular velocity (Appendix~\ref{app:orbits}). Normalizing the four-velocity gives
\begin{equation}
 u^t=\left[-\left(g_{tt}+2g_{t\varphi}\Omega^*_+
              +g_{\varphi\varphi}(\Omega^*_+)^2\right)\right]^{-1/2}.
\end{equation}
Let $L_{\rm ICO}$ denote the specific angular momentum $L=u_\varphi$ of the gas at the ICO. At $r<r_{\rm ICO}$, we prescribe a radial outflow. With $q=r/r_{\rm ICO}$ and $S(q)=3q^2-2q^3$, we set
\begin{equation}
 L(r)=L_{\rm ICO}S(q),\qquad \widehat v_r(r)=0.2\,[1-S(q)] ,
\end{equation}
Here $\widehat v_r$ is the radial velocity measured by a zero-angular-momentum observer, with positive values indicating outflow. Moving inward from the ICO, $\widehat v_r$ increases from zero and approaches $0.2$ as $r\to0$. In quasi-isotropic coordinates, the covariant radial component of the four-velocity is
\begin{equation}
 u_r=\sqrt{\frac{gh}{f}}\,\widehat v_r
     \sqrt{\frac{1+fL(r)^2/(gr^2)}{1-\widehat v_r^2}} .
\end{equation}
We set $u^\theta=0$ and determine the remaining components from $u_\varphi=L(r)$ and $u^\mu u_\mu=-1$. The dash-dotted curve in the right panel of Fig.~\ref{fig:glm} shows $u_r$ as a function of radius. It is positive inside the ICO and falls continuously to zero at the ICO, joining the outer circular flow. The disk emissivity is below its peak throughout the prescribed outflow region. In the Kerr comparison disk, by contrast, gas inside the ISCO plunges inward with the energy and angular momentum it has at the ISCO.

We then construct thin-disk images by backward ray tracing~\cite{huQEDEffectBlack2021, Hou:2022eev}. All null-geodesic calculations use the mass $M$ of the corresponding spacetime as the unit of length. We use stereographic projection to assign an initial ray direction to each pixel $(x,y)$, integrate Hamilton's equations backward, and record the radius $r_n$ of each crossing of the equatorial disk. Under the assumption of broadband emission, conservation of $I_\nu/\nu^3$ in vacuum gives the observed specific intensity of the pixel~\cite{grallaShapeBlackHole2020}
\begin{equation}
 I_{\rm o}(x,y)=\sum_{n=1}^{\Neq(x,y)}g_n^3 I_{\rm em}(r_n),\qquad
 g_n=\frac{|u^\mu_{\rm obs}p_\mu|_{\rm o}}{|u^\mu p_\mu|_n}.\label{eq:intensity}
\end{equation}
Here $\Neq(x,y)$ is the total number of equatorial crossings in either direction, and $g_n$ is the frequency-shift factor at the $n$th crossing. The photon four-momentum is $p_\mu$, and $u^\mu$ and $u^\mu_{\rm obs}$ are the four-velocities of the gas and the observer, respectively. The subscripts $\mathrm{o}$ and $n$ indicate evaluation at the observer and at the $n$th crossing, respectively.

\section{Chaotic structure in thin-disk images}\label{sec:chaos}

\begin{figure}[!ht]
    \centering
    \includegraphics[width=\linewidth]{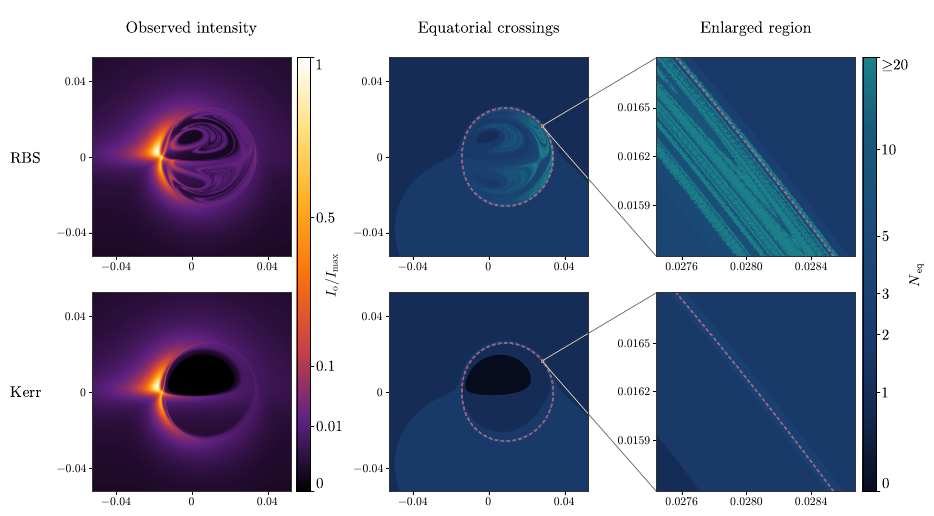}
    \caption{Thin-disk intensity and equatorial crossing counts at $80^\circ$ for the RBS with $\omega_1^{(1)}/\mu=0.6456$ (top) and the spin-matched Kerr black hole with $\chi=0.8980$ (bottom). From left to right, the columns show normalized intensity $I_{\rm o}/I_{\max}$ with the Kerr ISCO emissivity prescription, crossing counts $\Neq$ over the same field of view, and zooms of the same upper-right region in both count maps. In the count maps, red dashed lines mark the Kerr critical curve, and the color scale saturates at $\Neq\geq20$.}
    \label{fig:chaos-comparison}
\end{figure}

Figure~\ref{fig:chaos-comparison} compares thin-disk images of the rotating boson star $\omega_1^{(1)}/\mu=0.6456$ and a spin-matched Kerr black hole ($\chi=0.8980$). We place a zero-angular-momentum observer at $r_{\rm obs}=200M$ and viewing inclination $\theta_{\rm obs} = 80^\circ$, and use the first emissivity prescription from Sec.~\ref{sec:disk-emission} for both images. Both intensity maps in the left column show a bright arc on the left due to Doppler boosting of gas moving toward the observer. The images differ most clearly in their interiors. The Kerr image contains a continuous dark region, whereas the RBS image shows multiple layers of nested fine arcs.

To relate the nested arcs inside the bright arc to the ray trajectories, we count the equatorial crossings $\Neq$ of the same rays used to make the intensity maps, pixel by pixel, with the results shown in the middle column of Fig.~\ref{fig:chaos-comparison}. In Eq.~\eqref{eq:intensity}, the intensity contributed at each crossing depends on the disk emissivity and frequency shift, while the sum's upper limit $\Neq$ depends only on the trajectory. Comparing the top left and top middle panels shows that the region of densely packed arcs in the RBS intensity map also contains multiple nested bands in the crossing-count map.

In the Kerr crossing-count map, the region of higher-order images shrinks to a narrow line, the Kerr critical curve generated by the FPOs of the Kerr spacetime, and the overall shape of this curve closely resembles the outer contour of the RBS chaotic region. We therefore overlay the spin-matched Kerr critical curve on the RBS crossing-count map to test whether it traces the outer boundary. On the scale of the full image, the red dashed curve marking the Kerr critical curve nearly coincides with that boundary. Magnifying the same segment of the outer boundary in the upper-right panel of Fig.~\ref{fig:chaos-comparison} shows that the outer boundary of the chaotic region in fact lies outside the Kerr critical curve. Although the Kerr critical curve and the outer boundary of the RBS chaotic region are distinct, their similarity suggests that the RBS's own FPOs may describe many features of the image.

\section{Fundamental photon orbits and image features}\label{sec:fpos}

\subsection{FPO families and their stability}

We use the same rotating boson star as in Sec.~\ref{sec:chaos}, with $\omega_1^{(1)}/\mu=0.6456$ and dimensionless spin $\chi=0.8980$ (Table~\ref{tab:sample}). FPOs are periodic in the reduced phase space of null geodesics. The photon has conserved energy $E_\gamma=-p_t$, axial angular momentum $L_\gamma=p_\varphi$, and impact parameter $\eta=L_\gamma/E_\gamma$. We search for FPOs using the reduced null-geodesic Hamiltonian with two degrees of freedom, setting $E_\gamma=1$ and holding $\eta$ fixed. On the equatorial Poincaré section $\Sigma_\eta^+$ defined by $\theta=\pi/2$ and $p_\theta>0$, we set the initial radial momentum to $p_r=0$ and scan the initial radius $r_0$ for periodic points of the Poincaré map. We use these candidates as starting values for Newton iteration to refine $r_0$. Appendix~\ref{app:return-map} gives the reduced equations, initial conditions, and periodicity criterion. Restricting the initial conditions to $p_r=0$ still excludes some orbit families, such as those antisymmetric under equatorial reflection.

\begin{figure}[!ht]
    \centering
    \includegraphics[width=\linewidth]{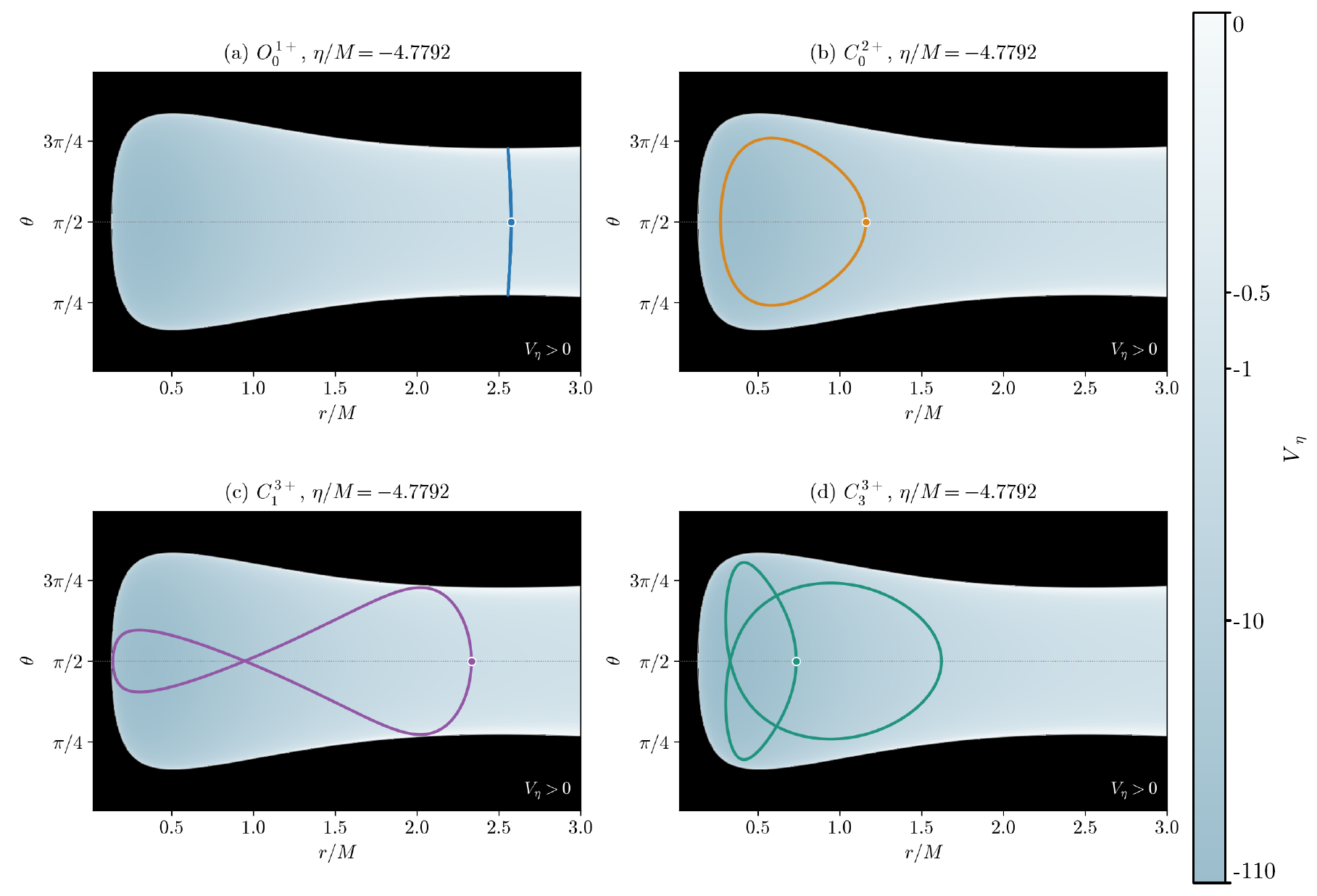}
    \caption{Representative FPO trajectories in the $(r/M,\theta)$ plane at $\eta/M=-4.7792$. Panels (a)--(d) show $\Oone$, $\Czero$, $\Cone$, and $\Cthree$, respectively, following the classification of Ref.~\cite{cunhaFundamentalPhotonOrbits2017}. The background shows the effective potential $V_\eta$ defined in Appendix~\ref{app:return-map} on a common color scale. The black regions satisfy $V_\eta>0$ and are inaccessible to null geodesics with the given $\eta$. The horizontal dotted lines mark the equatorial plane $\theta=\pi/2$.}
    \label{fig:representatives}
\end{figure}

Following Ref.~\cite{cunhaFundamentalPhotonOrbits2017}, we label orbit families by $O_{n_s}^{n_r\pm}$ or $C_{n_s}^{n_r\pm}$. The letters $O$ and $C$ denote open curves with endpoints and closed curves in the meridional projection, respectively. The subscript $n_s$ counts self-intersections of the projected curve, and the superscript $n_r$ counts the distinct locations where the orbit intersects the equatorial plane. The plus and minus signs indicate symmetry and antisymmetry under equatorial reflection, respectively. For example, the $\Cone$ orbit in the lower left of Fig.~\ref{fig:representatives} is equatorially symmetric, has a closed meridional projection with one self-intersection, and meets the equatorial plane at three distinct locations. Resolving orbits with more self-intersections and equatorial crossings generally requires higher numerical precision, so we examine the four orbit families shown in Fig.~\ref{fig:representatives}.

We determine the linear stability of each FPO from the eigenvalues of the Jacobian of the Poincaré return map over one primitive period, as described in Appendix~\ref{app:fpo-stability}. A single impact parameter $\eta$ can correspond to different orbits, as shown in Fig.~\ref{fig:representatives}, so to remove this parameter degeneracy, we further characterize each orbit by the largest radius among its equatorial intersections with $p_r=0$ and its maximum angular excursion from the equatorial plane,
\begin{align}
 r_{\rm eq,out}
 &=\max\left\{r(\lambda)\;\middle|\;
 \theta(\lambda)=\frac{\pi}{2},\;
 p_r(\lambda)=0,\;
 0\leq\lambda<T\right\},\label{eq:fpo-equatorial-radius}\\
 \Delta\theta
 &=\max\left\{\frac{\pi}{2}-\theta(\lambda)
 \;\middle|\;0\leq\lambda<T\right\}.\label{eq:fpo-angular-excursion}
\end{align}
Here $\lambda$ is the affine parameter and $T$ is one full period of the FPO in the $(r,\theta)$ plane. The angular excursion satisfies $0\leq\Delta\theta\leq\pi/2$ and folds back as the family passes through the near-axis limit $\Delta\theta=\pi/2$. To unfold this reversal when plotting the families, we define
\begin{equation}
 \widetilde{\Delta\theta}=
 \begin{cases}
 \pi-\Delta\theta, & \text{on }\mathcal B_+,\\[2pt]
 \Delta\theta, & \text{otherwise},
 \end{cases}\label{eq:fpo-display-angle}
\end{equation}
Here $\mathcal B_+$ is the segment of the orbit family between the two near-axis limits at $\Delta\theta=\pi/2$. We reflect the angular excursion only on this segment.

\begin{figure}[!ht]
    \centering
    \includegraphics[width=\linewidth]{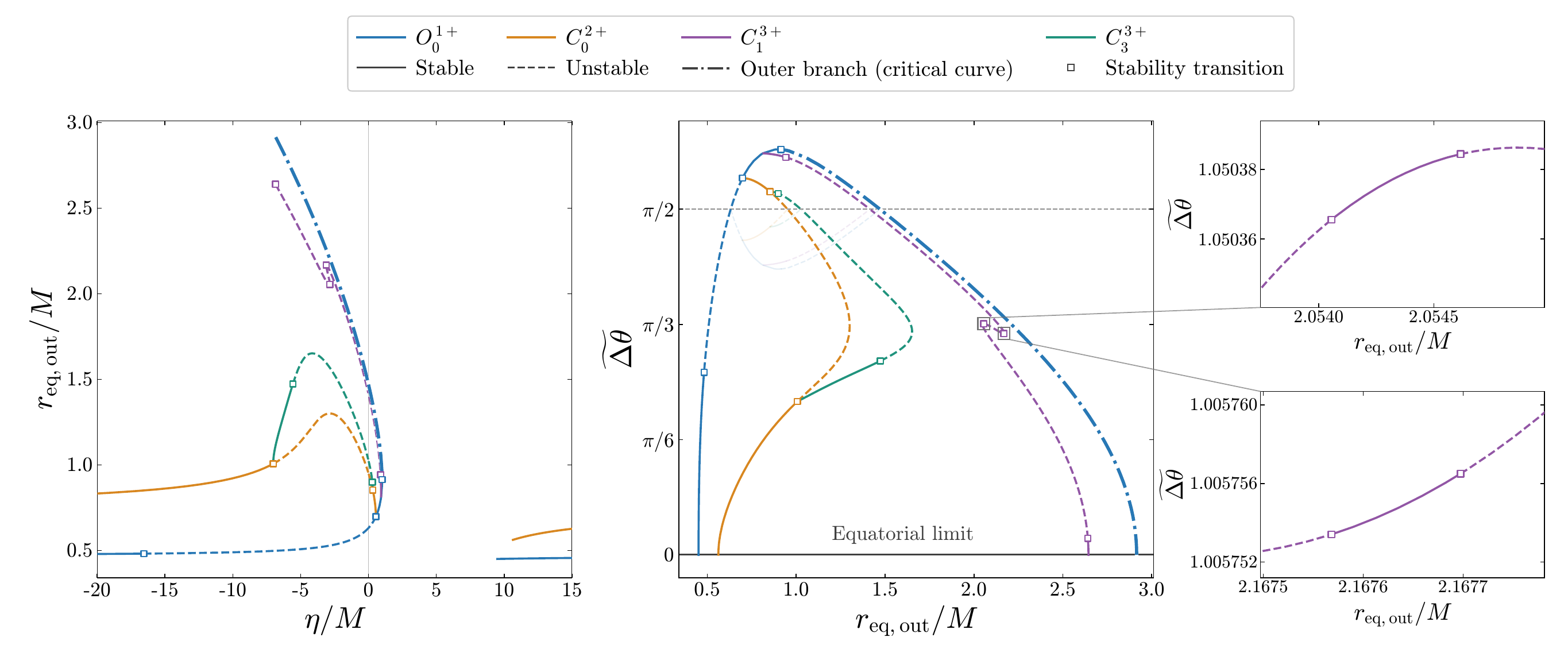}
    \caption{FPO families and their linear stability. The left panel shows the equatorial intersection radius $r_{\rm eq,out}/M$ as a function of $\eta/M$. The middle panel shows the unfolded angular excursion $\widetilde{\Delta\theta}$ from Eq.~\eqref{eq:fpo-display-angle} as a function of $r_{\rm eq,out}/M$. The right panel enlarges two narrow stable intervals of the $\Cone$ family. Colors distinguish the orbit families, solid and dashed curves indicate linearly stable and unstable segments, and open squares mark stability transitions. The blue dash-dotted line marks the outer $\Oone$ branch associated with the critical curve.}
    \label{fig:families}
\end{figure}

Figure~\ref{fig:families} shows the four FPO families in the $(\eta/M,r_{\rm eq,out}/M)$ and $(r_{\rm eq,out}/M,\widetilde{\Delta\theta})$ parameter planes. Dashed and solid curves represent linearly unstable and stable orbits, respectively. The yellow and blue curves in the left panel extend to $\eta=-\infty$ and reappear from $\eta=+\infty$. This behavior is related to the ergoregion because it allows zero-energy photon orbits. When the unnormalized conserved energy $E_\gamma$ passes through zero along the family while $L_\gamma$ remains nonzero, the impact parameter $\eta$ diverges while the orbit family itself continues smoothly. The middle panel shows that the two ends of the $\Oone$ family connect to the equatorial light rings and that the other families bifurcate from $\Oone$. The $\Oone$ family has two unstable branches, both of which can be matched to ray directions on the observer's screen. We call the blue dash-dotted segment connected to the unstable equatorial light ring the outer $\Oone$ branch and the blue dashed segment the inner $\Oone$ branch.

\FloatBarrier

\subsection{Boundaries of the chaotic region}\label{sec:fpo-critical-curves}

For a given viewing inclination and impact parameter $\eta$, we choose an initial direction along the constant-$\eta$ curve on the screen and trace the ray backward. We adjust the initial direction so that the ray enters the neighborhood of the chosen unstable FPO close to the local stable manifold for backward integration. We then continue integrating for several periods to check whether the ray approaches the FPO, thereby finding one screen point matched to that FPO. By varying $\eta$ along an orbital branch, we trace a curve through the matched screen points. Appendix~\ref{app:screen-matching} gives the full matching procedure and the acceptance criterion.

\begin{figure}[!ht]
    \centering
    \includegraphics[width=\linewidth]{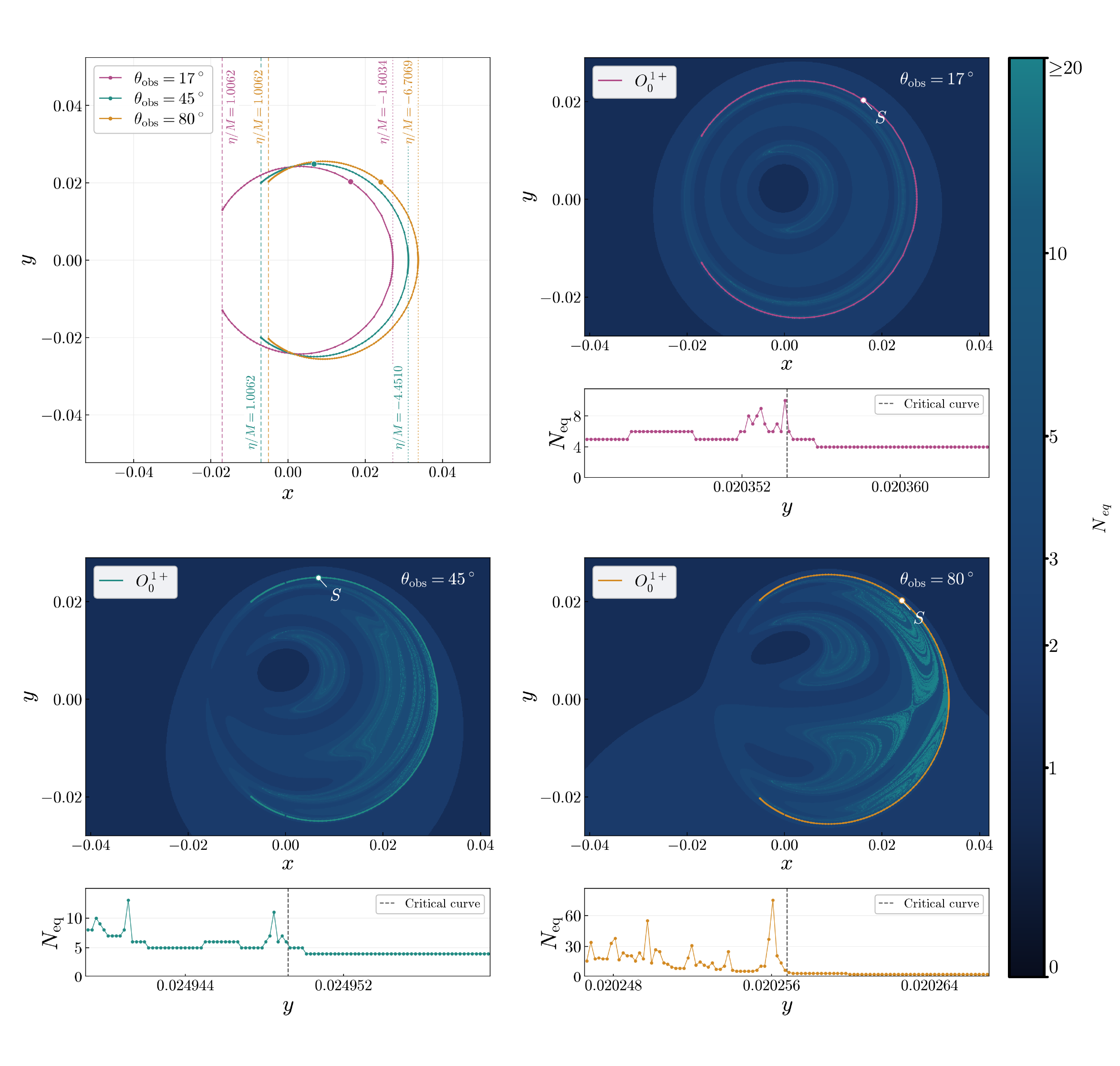}
    \caption{Critical curves for the $\omega_1^{(1)}/\mu=0.6456$ RBS, traced by the outer $\Oone$ branch connected to the unstable equatorial light ring. The upper-left panel compares $\theta_{\rm obs}=17^\circ$, $45^\circ$, and $80^\circ$, with vertical lines marking the endpoints and their $\eta/M$ values. The upper-right, lower-left, and lower-right panels overlay the respective curves on equatorial crossing-count maps and show profiles through $S$. The map color scale saturates at $\Neq\geq20$.}
    \label{fig:outer}
\end{figure}

\begin{figure}[!ht]
    \centering
    \includegraphics[width=\linewidth]{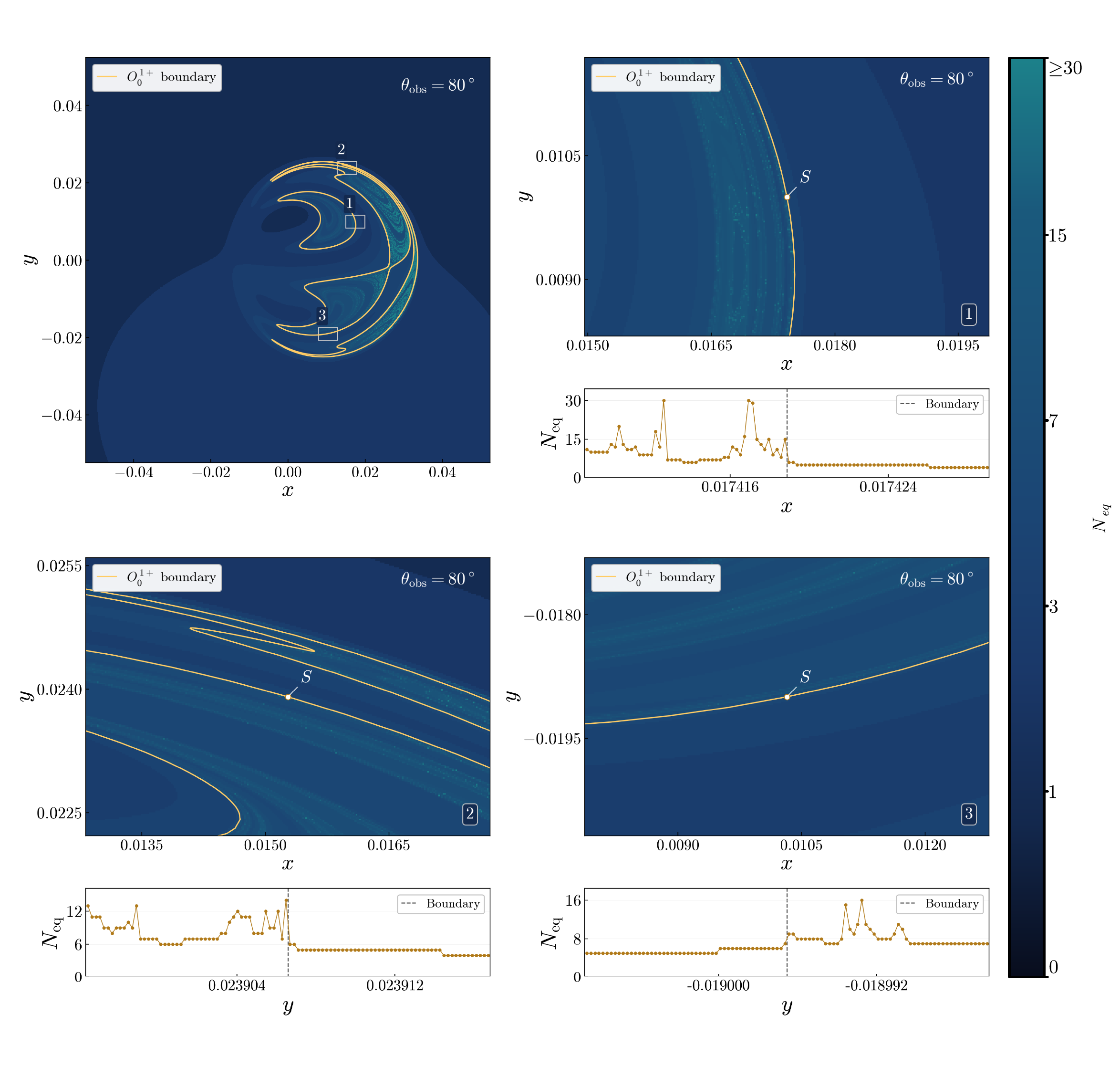}
    \caption{Internal boundaries associated with the outer $\Oone$ branch overlaid on the equatorial crossing-count map at $\theta_{\rm obs}=80^\circ$. The figure enlarges regions 1--3 and shows crossing-count profiles through the points marked $S$ below the corresponding panels. Dashed lines mark the positions of the boundaries, and the color scale saturates at $\Neq\geq30$.}
    \label{fig:islands}
\end{figure}

The upper-left panel of Fig.~\ref{fig:outer} shows the screen curves associated with the outer $\Oone$ branch at $\theta_{\rm obs}=17^\circ$, $45^\circ$, and $80^\circ$. The other three panels overlay the curves on their respective equatorial crossing-count maps. At the horizontal coordinate $x$ of the marked point $S$, we sample $100$ points along $y$ across the curve and reintegrate a ray at each point. The sampling interval spans $0.2$ pixels of the original image. All three profiles show that, near the curve marked by the vertical dashed line, $\Neq$ transitions from relatively smooth variations on the outside to pronounced fluctuations on the inside. Among the FPO branches examined, only this branch traces the outer boundary of the chaotic region shown here.

At all three inclinations, the left endpoint corresponds to the same stability transition on the outer branch and therefore to the same impact parameter $\eta$. That value of $\eta$ maps to a different screen position at each inclination. The limiting value of $\eta$ on the right, however, varies with viewing inclination. The unstable equatorial light ring projects onto the critical curve only at $\theta_{\rm obs}=90^\circ$.

Figure~\ref{fig:outer} shows only the screen matches to the outer $\Oone$ branch along the outer boundary of the chaotic region. Inside this boundary, narrow bands with pronounced fluctuations in $\Neq$ alternate with regions where the count varies more smoothly, forming several internal island boundaries. We therefore conjecture that the same outer $\Oone$ branch that traces the outermost boundary can also trace these internal boundaries.

To test this, we search the interior of the $\theta_{\rm obs}=80^\circ$ image for directions matched to the outer $\Oone$ branch and overlay the resulting curves in yellow on the crossing-count map in Fig.~\ref{fig:islands}. Boxes in the upper-left panel mark three regions to be enlarged, located to the right of the upper island, in the nested arc bands near the top, and at the edge of the lower island, respectively. The upper-right, lower-left, and lower-right panels enlarge regions 1, 2, and 3. Each enlargement is accompanied by a profile of $\Neq$ through the marked point $S$. We sample along the horizontal screen coordinate $x$ in region 1 and along the vertical coordinate $y$ in regions 2 and 3. Vertical dashed lines in the profiles mark the positions of the yellow curves. The count fluctuates mainly to the left of the dashed lines in regions 1 and 2 whereas in region 3 it fluctuates mainly to the right. All three matched positions separate strongly fluctuating counts from smoother ones, confirming that the same outer branch traces the internal island boundaries shown here.

These screen matches show that the outer $\Oone$ branch traces the outer boundary of the chaotic region and some internal island boundaries. This branch is a continuation of the unstable equatorial light ring in parameter space, so the existence of the light ring is a condition for the formation of these chaotic boundaries and a necessary condition for chaotic features to appear in the images. As we further show in Sec.~\ref{sec:appearance}, chaotic features in thin-disk images indeed occur only in configurations with retrograde equatorial light rings. For configurations in which the pair of equatorial light rings has just formed, the outer branch connected to the unstable ring spans a narrow interval of impact parameters $\eta$, with a correspondingly small chaotic region on the screen. This region may be difficult to resolve at finite screen resolution. Local magnification and finer ray sampling can still reveal nested bands with self-similar structure.

\subsection{FPOs inside the chaotic region}

\begin{figure}[!ht]
    \centering
    \includegraphics[width=\linewidth]{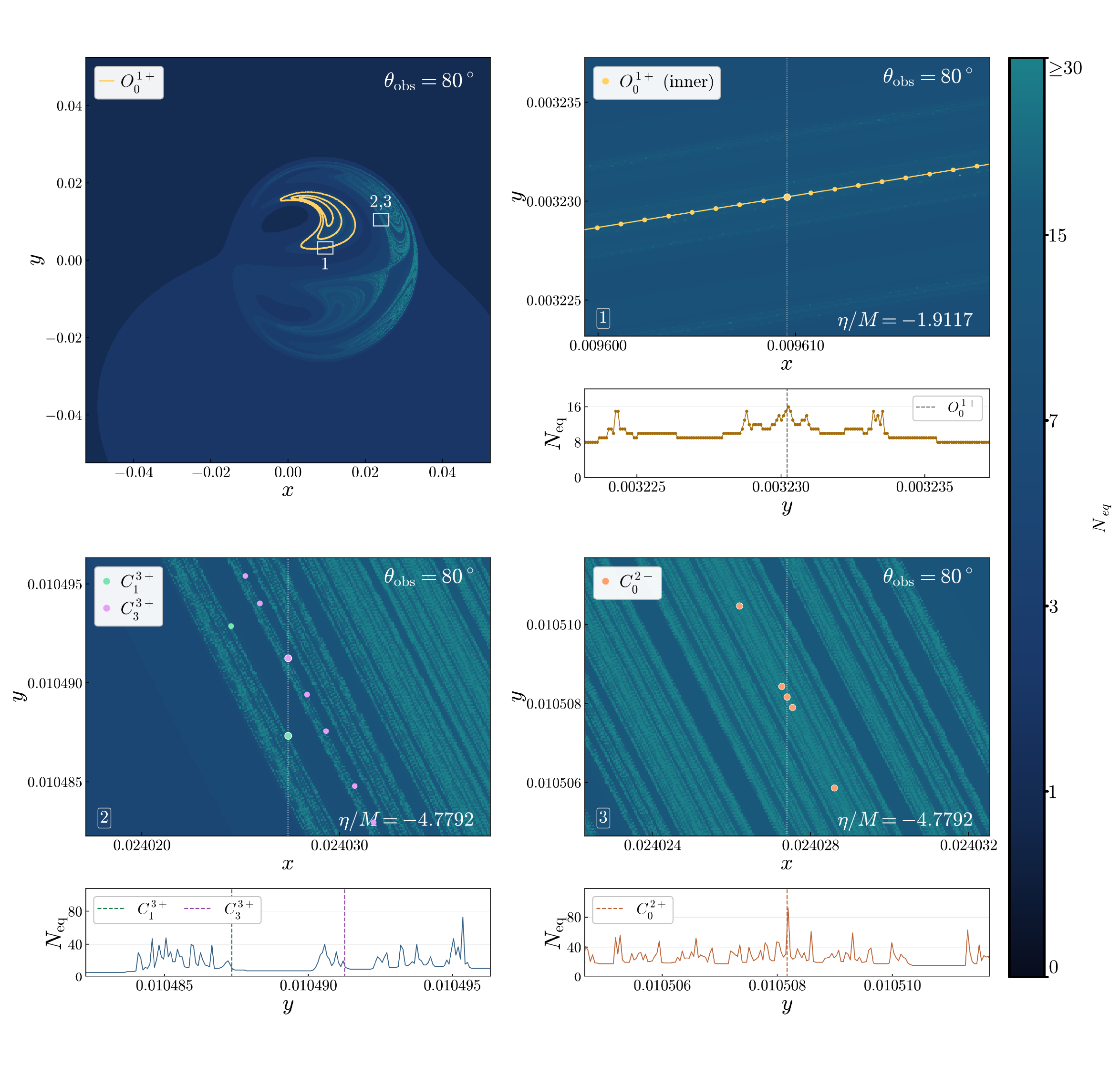}
    \caption{FPO structures inside the chaotic region in the equatorial crossing-count map at $\theta_{\rm obs}=80^\circ$. Colored curves and points mark the indicated FPO families. Regions 1--3 are enlarged, with crossing-count profiles below and dashed lines marking the screen positions of the corresponding FPOs.}
    \label{fig:internal}
\end{figure}

We use the method of the preceding subsection to match the remaining unstable FPOs to screen directions and examine the structures they correspond to inside the image. We first examine the inner $\Oone$ branch. In the upper-left panel of Fig.~\ref{fig:internal}, directions matched to the inner branch form several yellow arcs inside a chaotic island. The upper-right panel enlarges region 1 and shows a segment of one matched curve. All three $\Neq$ profiles are sampled along constant-$\eta$ curves and use the vertical screen coordinate $y$ as the horizontal axis. In region 1, the profile is taken at $\eta/M=-1.9117$, and the matched position marked by the vertical dashed line coincides with a local peak.

Regions 2 and 3 lie in the same area of densely packed arcs, outlined in the upper-left panel. The lower panels enlarge these regions and show the screen matches for the three $C$-type orbits at $\eta/M=-4.7792$. In region 2, as $y$ increases across the matched positions of $\Cone$ and $\Cthree$, $\Neq$ passes in each case from a band with pronounced fluctuations into an interval with lower, more smoothly varying counts. In region 3, the matched position of $\Czero$ lies on a narrow peak, with the count falling on either side, as for the inner $\Oone$ branch.

Screen positions matched to the inner $\Oone$ branch and the three $C$-type orbits are distributed throughout the interior of the chaotic region. The three local regions in Fig.~\ref{fig:internal} illustrate their representative appearances in the crossing-count map.

Motivated by studies of lensing bands in Kerr spacetime~\cite{grallaShapeBlackHole2020,Paugnat:2022qzy}, we introduce an effective screen width associated with an unstable FPO to quantify these differences. At fixed $\eta$, let $y_\ast$ be the screen coordinate of a ray asymptotic to the chosen FPO and define $s=y-y_\ast$. For nearby rays that enter the local neighborhood of this FPO, we decompose the equatorial crossing count as
\begin{equation}
 \Neq(s)=N_{\rm in}(s)+\Nloc(s)+N_{\rm out}(s).\label{eq:fpo-crossing-decomposition}
\end{equation}
Here $N_{\rm in}$, $\Nloc$, and $N_{\rm out}$ count the equatorial crossings before the ray enters the FPO neighborhood, while it remains there, and after it leaves, respectively. Estimating $\Nloc(s)$ therefore requires finding how long a ray with an initial screen offset $s$ stays near the orbit.

Figure~\ref{fig:map} illustrates how we compare nearby rays on the Poincaré section $\Sigma_\eta^+$. On this section, let $U$ be a disk of radius $\delta$ centered on the fixed point $\boldsymbol z_\ast$, within which we use the linearized return map. We regard the selected FPO as governing the segment of the ray for which successive iterates of the full-period return map remain in $U$, and include all equatorial crossings on that segment in $\Nloc$. Let $k_\ast$ be the index of the reference ray's first equatorial crossing within $U$ with $p_\theta>0$. For each nearby ray, the map $\mathcal T_{k_\ast}$ gives the section point at the same crossing index. Its displacement $\Delta\boldsymbol z_{k_\ast}(s)$ from the fixed point has amplitude $a_u(s)$ along the unstable direction. Appendix~\ref{app:screen-matching} defines these quantities in detail.

In the linear approximation, the ray with $s=0$ enters the neighborhood on the stable manifold, so $a_u(0)=0$. If the image of the screen curve on the section intersects this manifold transversely, a small screen offset produces an unstable component proportional to $s$,
\begin{equation}
 a_u(s)=Cs+\mathcal O(s^2).\label{eq:fpo-screen-amplitude}
\end{equation}
Here $C=\left.\dd a_u/\dd s\right|_{s=0}$ measures the linear response of the unstable amplitude to a screen offset. Over each primitive period, the stable component decays and the magnitude of the unstable component grows by a factor $|\Lambda_u|$, the modulus of the unstable eigenvalue. The ray leaves $U$ when the growing component reaches the neighborhood radius $\delta$. For a ray that remains near the orbit for $n_0$ periods, we have
\begin{equation}
 \delta\simeq|\Lambda_u|^{n_0}|Cs|,
 \qquad s_0=\frac{\delta}{|C|},
\end{equation}
Here $s_0$ is the corresponding screen-coordinate scale. This gives the residence time in units of the primitive period,
\begin{equation}
 n_0(s)\simeq\frac{\ln(s_0/|s|)}{\ln|\Lambda_u|},
 \qquad 0<|s|<s_0.\label{eq:fpo-local-residence}
\end{equation}
Counting both directions, the FPO crosses the equatorial plane $m_{\rm eq}$ times per primitive period. A ray that remains near the orbit for $n_0(s)$ periods therefore contributes a local crossing count of
\begin{equation}
 \Nloc(s)\simeq m_{\rm eq}n_0(s)
 \simeq\frac{m_{\rm eq}}{\ln|\Lambda_u|}\ln\left(\frac{s_0}{|s|}\right).\label{eq:local}
\end{equation}
To measure the screen width associated with the selected FPO, we require its contribution $\Nloc$ to substantially exceed the combined contribution $N_{\rm in}+N_{\rm out}$. To this end, we impose a lower threshold $N_\ast$ on $\Nloc$ and define the effective width $W_{\rm eff}(N_\ast)$ as the length of the screen interval satisfying $\Nloc(s)>N_\ast$. The logarithmic dependence above gives
\begin{equation}
 W_{\rm eff}(N_\ast)=2|s|
 \simeq 2s_0\exp\!\left[-\frac{\ln|\Lambda_u|}{m_{\rm eq}}N_\ast\right].\label{eq:width}
\end{equation}
The exponential decay rate per equatorial crossing is $\gamma_{\rm eq}=\ln|\Lambda_u|/m_{\rm eq}$. The factor of $2$ assumes that the intervals satisfying $\Nloc>N_\ast$ on the $s>0$ and $s<0$ sides are approximately symmetric.

This width gives the screen scale over which the selected orbit contributes repeated disk crossings. Each crossing contributes a term to the observed intensity, so a wider interval can produce a larger brightness enhancement within one resolution element of the observed image.

\begin{table*}[!ht]\centering
\caption{Effective screen widths from Eq.~\eqref{eq:width}. The disk radius $\delta$ satisfies the $1\%$ linearization criterion for perturbations sampled near the stable and unstable eigendirections (Appendix~\ref{app:fpo-errors}). Here $\gamma_{\rm eq}=\ln|\Lambda_u|/m_{\rm eq}$. Both $s_0$ and $W_{\rm eff}(N_\ast)\simeq 2s_0 e^{-\gamma_{\rm eq} N_\ast}$ are expressed in continuous screen coordinates. The last two columns give the base-10 logarithms of the effective widths.}\label{tab:width}
\small\renewcommand{\arraystretch}{1.15}
\begin{tabular*}{\textwidth}{@{\extracolsep{\fill}}lrrrrrr@{}}
\toprule
Orbit & $\eta/M$ & $\delta$ & $s_0$ & $\gamma_{\rm eq}$ & $\log_{10}W_{\rm eff}(10)$ & $\log_{10}W_{\rm eff}(50)$\\
\midrule
Outer $\Oone$ branch & $-4.7792$ & $9.42\times10^{-5}$ & $4.4451\times10^{-12}$ & 3.0004 & $-24.08$ & $-76.20$\\
Inner $\Oone$ branch & $-1.9117$ & $1.13\times10^{-2}$ & $1.1750\times10^{-10}$ & 0.7329 & $-12.81$ & $-25.54$\\
$\Cone$   & $-4.7792$ & $1.57\times10^{-4}$ & $5.5728\times10^{-14}$ & 1.3594 & $-18.86$ & $-42.47$\\
$\Cthree$ & $-4.7792$ & $1.34\times10^{-3}$ & $5.8747\times10^{-13}$ & 0.6169 & $-14.61$ & $-25.33$\\
$\Czero$  & $-4.7792$ & $1.23\times10^{-2}$ & $6.4148\times10^{-10}$ & 0.3858 & $-10.57$ & $-17.27$\\
\bottomrule
\end{tabular*}
\end{table*}

Table~\ref{tab:width} helps explain why these orbits appear differently in the crossing-count map. For the outer $\Oone$ branch and the $\Cone$ family, the effective widths are extremely small. Their local contributions are concentrated in screen intervals too narrow to resolve easily by direct sampling at finite resolution. The inner $\Oone$ branch and the $\Czero$ family have larger effective widths, so $\Nloc$ can contribute appreciably over a wider interval around each matched screen position. This is consistent with the crossing-count peaks associated with these orbits.

\begin{figure}[!ht]
    \centering
    \includegraphics[width=\linewidth]{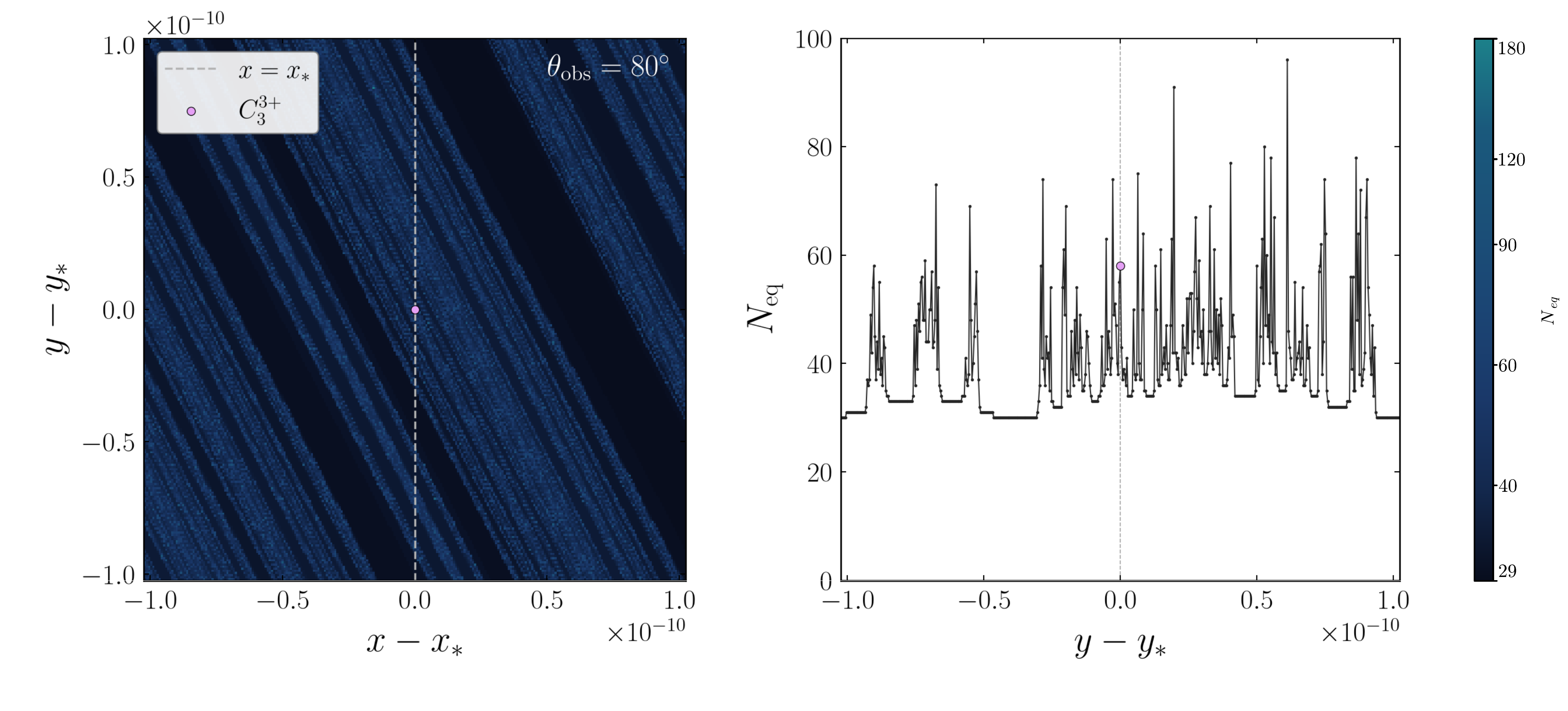}
    \caption{Highly magnified view around the screen position of a $\Cthree$ orbit at $\theta_{\rm obs}=80^\circ$. The left panel shows the equatorial crossing-count map centered on $(x_\ast,y_\ast)$, and the right panel shows the crossing-count profile along $x=x_\ast$. The purple markers indicate the FPO's screen position.}
    \label{fig:zoom}
\end{figure}

At coarser resolution, the small screen scale $s_0$ makes the local enhancement near $\Cthree$ difficult to resolve. Its $s_0$ is about $1/200$ of that of the inner $\Oone$ branch, and the predicted width at $N_\ast=10$ is smaller than those for the inner $\Oone$ branch and the $\Czero$ orbit (Table~\ref{tab:width}). In the wider field of view of Fig.~\ref{fig:internal}, the $\Cthree$ and $\Cone$ orbits trace internal band edges, much as the outer $\Oone$ branch traces the outer boundary of the chaotic region. Once the sampling offset lies within $0<|s|<s_0$, the decay rate $\gamma_{\rm eq}$ determines how quickly the local crossing count grows under further magnification. Equation~\eqref{eq:local} predicts an increase of about $\ln(10)/\gamma_{\rm eq}$ local crossings for every tenfold decrease in $|s|$. The local crossing count therefore grows faster for $\Cthree$, whose $\gamma_{\rm eq}=0.6169$ is smaller than the inner $\Oone$ branch's $\gamma_{\rm eq}=0.7329$. Figure~\ref{fig:zoom} enlarges the screen position $(x_\ast,y_\ast)$ of $\Cthree$ at $\theta_{\rm obs}=80^\circ$, over an offset range of $10^{-10}$ in each screen coordinate. The left panel resolves fine bands, and the profile along $x=x_\ast$ in the right panel shows an elevated total crossing count $\Neq$ at the marked position and several narrow peaks nearby.

Some narrow peaks in Fig.~\ref{fig:zoom} may occur when a ray passes through the neighborhoods of two unstable FPOs in succession. Small changes in the initial screen direction can change how long the ray spends near each orbit and hence the total number of equatorial crossings. We conjecture that this competition leads to chaotic scattering for most rays in this region, making their paths difficult to predict at finite angular precision.

\FloatBarrier

\section{Imaging with different thin-disk prescriptions, viewing inclinations, and angular resolutions}\label{sec:appearance}

\subsection{Varying the disk emission location and viewing inclination}

\begin{figure}[!hb]
    \centering
    \includegraphics[width=\linewidth]{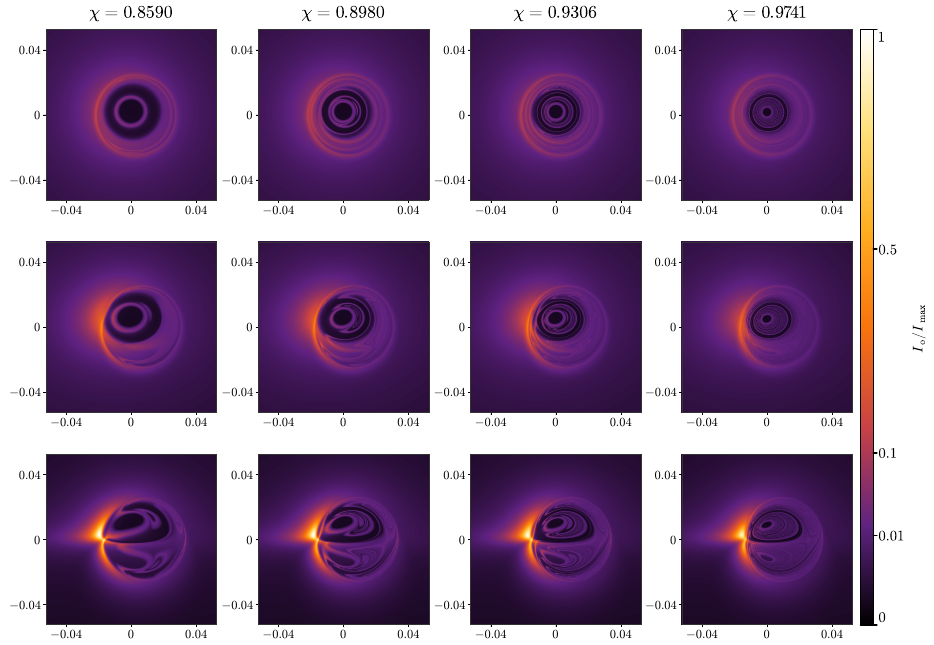}
    \caption{Thin-disk images of rotating boson stars with $k=1$ using the Kerr ISCO emissivity prescription ($\beta=r_{\rm ISCO,Kerr}$). From left to right, the columns show the first four configurations in Table~\ref{tab:sample}, and from top to bottom, the viewing inclinations are $17^\circ$, $45^\circ$, and $80^\circ$. The color scale shows normalized intensity.}
    \label{fig:isco1}
\end{figure}

\begin{figure}[!ht]
    \centering
    \includegraphics[width=\linewidth]{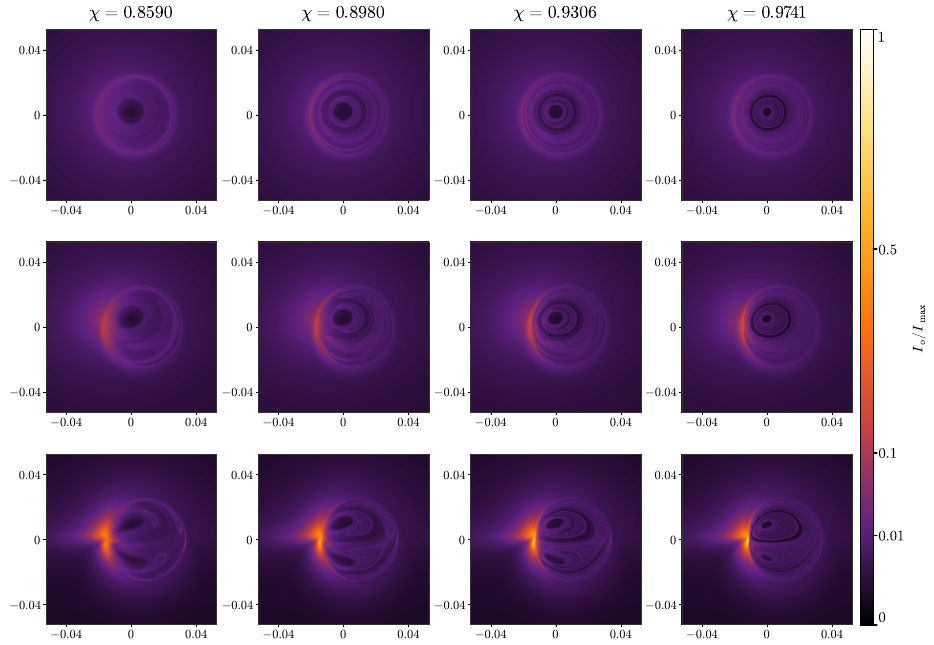}
    \caption{Thin-disk images of rotating boson stars with $k=1$ using the RBSs' own ICO emissivity prescription ($\beta=r_{\rm ICO}$). From left to right, the columns show the first four configurations in Table~\ref{tab:sample}. From top to bottom, the viewing inclinations are $17^\circ$, $45^\circ$, and $80^\circ$. The color scale shows normalized intensity.}
    \label{fig:ico1}
\end{figure}

To see how the location of disk emission affects the visibility of the fine arcs, we compare thin-disk images for the first four $k=1$ configurations in Table~\ref{tab:sample} under the two emissivity prescriptions (Figs.~\ref{fig:isco1} and \ref{fig:ico1}). The configurations appear in the same order from left to right, and the viewing inclinations from top to bottom are $17^\circ$, $45^\circ$, and $80^\circ$. In each pair of corresponding panels, we vary the emissivity parameter $\beta$ at fixed spacetime, viewing inclination, and disk velocity field.

For the $\chi=0.8980$ configuration in the second column, the Kerr ISCO prescription gives a sharp boundary between the inner ring and the darker annulus at low inclination. Using the RBS's own ICO instead moves the main emitting region inward. It follows from Eq.~\eqref{eq:intensity} that the ray corresponding to the same pixel has the same crossing radii and frequency shifts under both prescriptions. As the emission peak moves inward, crossings of the inner disk near the new peak contribute relatively more intensity. Correspondingly, the distribution of emission in the image interior becomes more continuous and the contrast between the fine rings and the surrounding emission decreases.

If most crossings of a ray occur in parts of the disk with low emissivity, its pixel can still be relatively dark even when $\Neq$ is large. Differences in the intensity contributed by adjacent rays can still produce fine stripes in these darker regions. At $80^\circ$, both prescriptions show similar nested contours inside the bright arc, and the contrast between the arc segments and the surrounding emission varies with the prescription. Moving the main emitting region inward thus changes the relative brightness and visibility of individual arcs, while the pattern formed by repeated disk crossings remains identifiable in the intensity maps.

As the inclination changes within a column, the two prescriptions show similar changes in morphology. The inner structure gradually changes from nearly concentric fine rings at $17^\circ$ to skewed arc bands, with nested arcs discernible above and below the central dark region at $80^\circ$ and Doppler boosting of the disk gas making the bright arc on the left more prominent.

\begin{figure}[!ht]
    \centering
    \includegraphics[width=\linewidth]{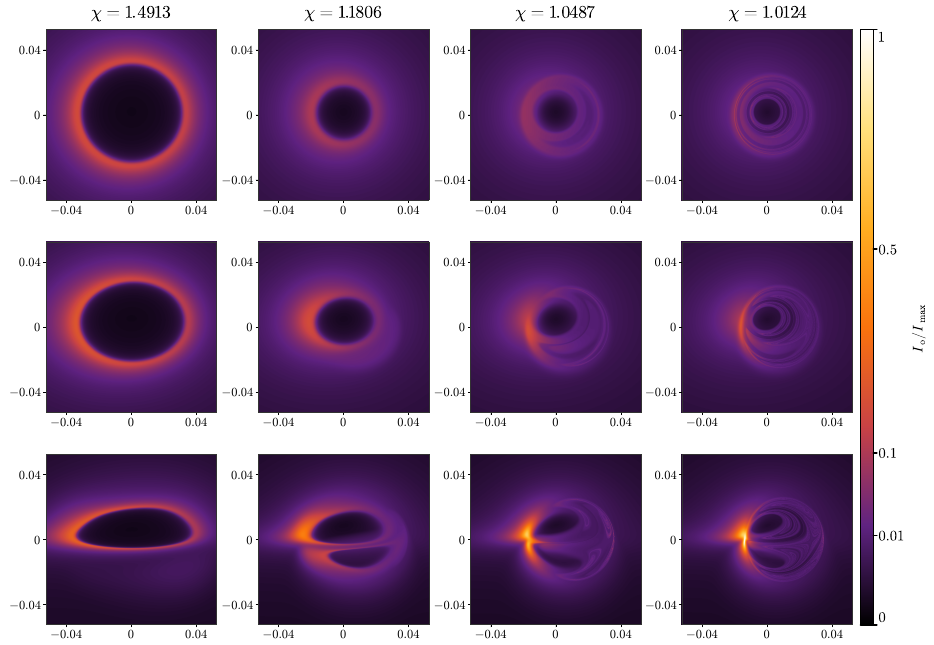}
    \caption{Thin-disk images of rotating boson stars with $k=3$ using the RBSs' own ICO emissivity prescription ($\beta=r_{\rm ICO}$). From left to right, the columns show the last four configurations in Table~\ref{tab:sample}. From top to bottom, the viewing inclinations are $17^\circ$, $45^\circ$, and $80^\circ$. The color scale shows normalized intensity.}
    \label{fig:ico3}
\end{figure}

Figure~\ref{fig:ico3} shows thin-disk images of the four $k=3$ configurations with $\chi>1$ using the ICO emissivity prescription. As listed in Table~\ref{tab:sample}, we find no retrograde equatorial light rings in the stated search interval for either configuration in the two left columns, $\omega_3^{(1)}/\mu=0.9$ and $0.8$, whereas each configuration in the two right columns, $\omega_3^{(1)}/\mu=0.66$ and $0.55$, has a pair of retrograde equatorial light rings. Each row has the same viewing inclination.

Consistent with Sec.~\ref{sec:fpo-critical-curves}, the left two columns show predominantly smooth disk images at all three inclinations, with no fine arcs from chaotic lensing. Taking the leftmost column as an example, the direct disk image forms a nearly circular bright ring at $17^\circ$. As the inclination increases, the ring stretches horizontally and Doppler boosting becomes more pronounced on the left. At $80^\circ$, the dark region in the second column splits into upper and lower portions with smooth edges. In contrast, the two configurations with retrograde equatorial light rings in the right columns show multiple layers of fine rings or arc bands in their interiors. At low inclination the inner rings are nearly concentric. At $80^\circ$, fine arcs form nested structures above and below the central dark region, with denser arc bands for the more compact $\omega_3^{(1)}/\mu=0.55$ configuration.

\subsection{Approximating finite observational resolution}

To examine how finite angular resolution affects the fine arcs and central brightness, we convert the thin-disk images to the angular scale of M87*. We use the first four RBS configurations in Table~\ref{tab:sample} and their spin-matched Kerr counterparts, all with the Kerr ISCO emissivity prescription. The observer is at $r_{\rm obs}=200M$, the field of view is $\pi/30$, and the image resolution is $1024\times1024$ pixels. We adopt $M=6.5\times10^9M_\odot$ and $D=16.8\,\mathrm{Mpc}$. Assuming that the disk and jet axes are aligned, we take $\theta_{\rm obs}=17^\circ$ from the EHT inclination estimate for the approaching jet~\cite{theeventhorizontelescopecollaborationFirstM87Shadow2019,theeventhorizontelescopecollaborationFirstM87Physical2019}. In the flat-space small-angle approximation, the angular width of a pixel is
\begin{equation}
 \Delta\theta_{\rm pix}\simeq
 \frac{200GM}{c^2D}\frac{\pi/30}{1024}
 =0.0781\,\mu\mathrm{as}.
 \label{eq:beam-pixel-scale}
\end{equation}

To approximate finite angular resolution, we convolve the sampled linear intensity $I$ with a circular Gaussian point-spread function,
\begin{align}
 G_\sigma(\Delta x,\Delta y)
 &=\frac{1}{\mathcal Z_\sigma}
   \exp\!\left[-\frac{\Delta x^2+\Delta y^2}{2\sigma_{\rm PSF}^2}\right],
 \label{eq:gaussian-psf}\\
 I_\sigma(i,j)
 &=\sum_{\Delta x,\Delta y}G_\sigma(\Delta x,\Delta y)
   I(i-\Delta x,j-\Delta y).
 \label{eq:gaussian-convolution}
\end{align}
Here $i,j$ index image pixels, $\Delta x,\Delta y$ are integer pixel offsets, and $\sigma_{\rm PSF}$ is the Gaussian standard deviation in pixels. We restrict the sum to $\Delta x^2+\Delta y^2\leq(6\sigma_{\rm PSF})^2$ and choose the normalization $\mathcal Z_\sigma$ so that $\sum_{\Delta x,\Delta y}G_\sigma=1$. The intensity outside the image is set to zero, and we take $I_\sigma=I$ when $\sigma_{\rm PSF}=0$. For the M87* comparison, we use a circular Gaussian beam with a full width at half maximum of $20\,\mu\mathrm{as}$, corresponding to the circular restoring beam used in the 2017 EHT reconstruction of M87* with the CLEAN deconvolution algorithm~\cite{theeventhorizontelescopecollaborationFirstM87Event2019}. At the pixel scale in Eq.~\eqref{eq:beam-pixel-scale}, the corresponding standard deviation is
\begin{equation}
 \sigma_{\rm PSF}=
 \frac{20\,\mu\mathrm{as}}{2\sqrt{2\ln 2}\,\Delta\theta_{\rm pix}}
 \simeq108.73.
 \label{eq:beam-pixel-sigma}
\end{equation}

\begin{figure}[!ht]
    \centering
    \includegraphics[width=\linewidth]{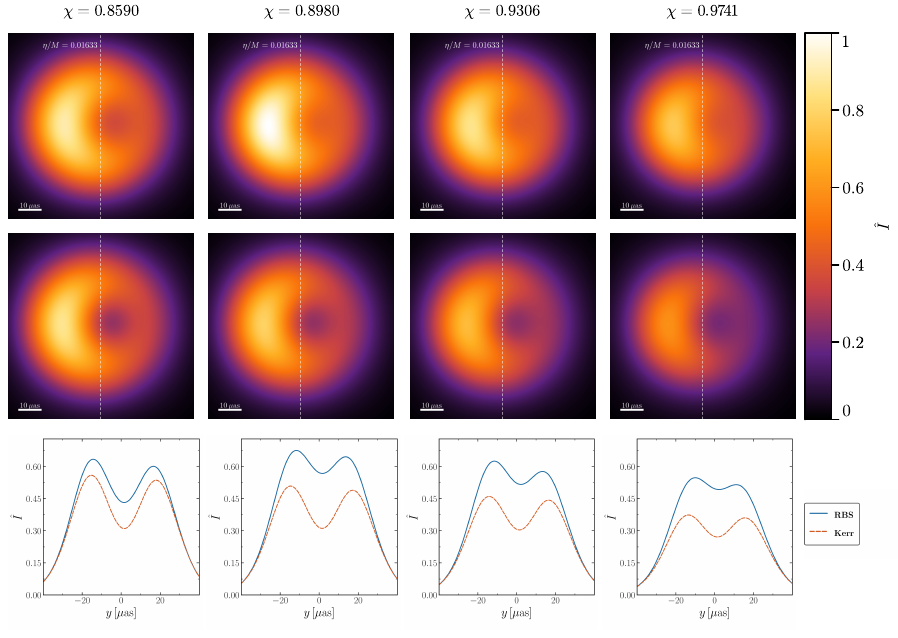}
    \caption{Thin-disk images for $\theta_{\rm obs}=17^\circ$ with the Kerr ISCO emissivity prescription, scaled to the angular size of M87* and convolved with a $20\,\mu\mathrm{as}$ circular Gaussian beam. The top row shows the first four RBS configurations in Table~\ref{tab:sample} from left to right, and the middle row shows their spin-matched Kerr counterparts. The bottom row shows intensity profiles along $\eta/M=+0.01633$ (solid blue for RBSs, dashed orange for Kerr). The white scale bar spans $10\,\mu\mathrm{as}$.}
    \label{fig:beam}
\end{figure}

The top and middle rows of Fig.~\ref{fig:beam} show four pairs of RBS and Kerr images at $\theta_{\rm obs} = 17^\circ$ after convolution using Eqs.~\eqref{eq:gaussian-psf} and \eqref{eq:gaussian-convolution}. The bottom row shows the normalized intensity as a function of $y$, sampled along the marked constant-$\eta$ curve. We find that Gaussian convolution smooths out the fine chaotic structure, but the broader ringlike or crescent-shaped emission remains visible. Unlike in the Kerr black hole images, convolution spreads the emission from fine arcs inside the RBS images into neighboring dark regions, making the central brightness depression shallower. Therefore, on the common intensity scale, the center of each convolved RBS image is brighter than that of its spin-matched Kerr counterpart, and this difference is also visible at the central minima of the intensity profiles.

\section{Discussion and conclusions}\label{sec:conclusion}

In this work, we present the first detailed analysis of the connection between FPOs and chaotic lensing in images of rotating boson stars. We find that the outer $\Oone$ branch, which connects to the unstable equatorial light ring, traces both the outer boundary of the chaotic region in thin-disk images of RBSs and the boundaries of several chaotic islands within it. Because this branch is a continuation of the unstable equatorial light ring in orbital parameter space, the presence of an equatorial light ring is a necessary condition for this type of chaotic structure to appear in RBS images. Images of configurations of different compactness support this conjecture. Of the four $k=3$ configurations imaged with the same ICO emissivity prescription, only the two with retrograde equatorial light rings exhibit nested fine arcs. When a pair of equatorial light rings first forms, the FPO branch connected to the unstable light ring spans a narrow range of impact parameters, and the corresponding chaotic region occupies only a small part of the observer's screen. Only by magnifying this region and sampling rays more finely can we resolve the nested bands and their self-similar pattern. Thus, even when equatorial light rings are present, images at finite resolution may show little evidence of chaos.

The screen positions matched to the inner $\Oone$ branch and the three $C$-type families all lie inside the chaotic region. The positions associated with the inner $\Oone$ branch and the $\Czero$ family coincide with local peaks in the equatorial crossing count, whereas the $\Cone$ and $\Cthree$ families mark band edges where the count changes abruptly. To explain this difference, we introduced the effective screen width of an unstable FPO. Our semianalytic estimate shows that this width decreases exponentially as the threshold for the number of equatorial crossings near the orbit increases. Its magnitude depends on both the instability of the orbit and the map from the observer's screen to the neighborhood of the orbit. When the effective screen width is much smaller than the sampling interval, the corresponding peak in the crossing count is difficult to resolve. However, when we magnified the region around the screen position of a $\Cthree$ orbit and sampled it more finely, we found several narrow peaks nearby. We suggest that these peaks may arise when rays pass successively through the neighborhoods of several unstable FPOs. Small changes in the initial ray direction can then substantially alter the time spent near each orbit, causing large fluctuations in the total number of equatorial crossings.

These results link chaotic structures on different scales in RBS images to the dynamics of unstable FPOs. Whether observations can resolve these fine structures also depends on the distribution of emitting matter and the angular resolution.

We find that, at fixed spacetime and viewing inclination, shifting the main emitting region of the thin disk largely preserves the nested contours of the fine arcs but markedly changes their contrast with the surrounding emission. As the viewing inclination increases, the nearly concentric fine rings gradually become skewed bands of arcs under both emissivity prescriptions. To simulate observations of M87*, we examine the effects of finite angular resolution and find that convolution smooths out the fine structure inside the chaotic region and spreads the emission initially concentrated in the fine arcs into adjacent dark regions. We also find that, in all four comparisons at a viewing inclination of $17^\circ$ with the Kerr ISCO emissivity prescription, the convolved RBS images show shallower central brightness depressions than their spin-matched Kerr counterparts. Emission from the fine chaotic arcs may therefore affect the central brightness distribution on larger scales even when observations cannot resolve the arcs themselves.

\section*{Acknowledgments}
We thank Jiewei Huang, Fan Zhou and Jiayan Jiang for their helpful discussions. We also thank Prof. Bin Chen for carefully reading the manuscript and for his valuable comments and suggestions. This work was supported in part by the National Natural Science Foundation of China under Grants 12575048, 12647105, 12575064, and 12247103. Zhen-Ming Xu acknowledges support from the Tang Scholar Program at Northwest University, and Minyong Guo acknowledges support from the Tang Scholar Program at Beijing Normal University.

\appendix
\section{Background solutions, global quantities, and equatorial circular orbits}\label{app:background}

\subsection{Numerical construction of the background solutions and global quantities}

We use the metric and scalar-field ansatz in Eqs.~\eqref{eq:metric} and \eqref{eq:field}, with gravitational coupling $\kappa=8\pi$. The action for a massive complex scalar field minimally coupled to gravity is
\begin{equation}
 S=\int\dd^4x\sqrt{-\det g_{\mu\nu}}
 \left[\frac{R}{2\kappa}-\nabla_\mu\Phi^*\nabla^\mu\Phi-\mu^2|\Phi|^2\right].
\end{equation}
Varying the action with respect to the metric and the complex scalar field gives the Einstein and Klein--Gordon equations,
\begin{align}
 G_{\mu\nu}=R_{\mu\nu}-\tfrac12 Rg_{\mu\nu}&=\kappa T_{\mu\nu},\\
 (\nabla_\mu\nabla^\mu-\mu^2)\Phi&=0.
\end{align}
where the stress-energy tensor is
\begin{equation}
 T_{\mu\nu}=\nabla_\mu\Phi^*\nabla_\nu\Phi+\nabla_\nu\Phi^*\nabla_\mu\Phi
 -g_{\mu\nu}\left(\nabla_\rho\Phi^*\nabla^\rho\Phi+\mu^2|\Phi|^2\right).
\end{equation}

We solve the Klein--Gordon equation together with four linear combinations of the Einstein equations for $f,g,h,W$ and $\phi$. Defining $\mathcal E^\mu{}_{\nu}=G^\mu{}_{\nu}-\kappa T^\mu{}_{\nu}$, we choose the following equations for the metric functions $f,g,h,W$,
\begin{equation}
\begin{aligned}
 \mathcal E_f&\equiv\mathcal E^r{}_r+\mathcal E^\theta{}_\theta
   +\mathcal E^\varphi{}_\varphi-\mathcal E^t{}_t-2W\mathcal E^t{}_\varphi=0,\\
 \mathcal E_g&\equiv\mathcal E^r{}_r+\mathcal E^\theta{}_\theta=0,\\
 \mathcal E_h&\equiv\mathcal E^\varphi{}_\varphi-\mathcal E^r{}_r
   -\mathcal E^\theta{}_\theta-W\mathcal E^t{}_\varphi=0,\\
 \mathcal E_W&\equiv\mathcal E^t{}_\varphi=0.
\end{aligned}
\end{equation}
This invertible linear combination diagonalizes the second-derivative terms of the metric functions. With $\mathcal L_2=\partial_r^2+r^{-2}\partial_\theta^2$, we obtain
\begin{equation}
\begin{aligned}
 gh\,\mathcal E_f&=\mathcal L_2 f+\cdots,&
 \frac{2g^2h}{f}\mathcal E_g&=\mathcal L_2 g+\cdots,\\
 \frac{2gh^2}{f}\mathcal E_h&=\mathcal L_2 h+\cdots,&
 -\frac{2fh}{r^2\sin^2\theta}\mathcal E_W&=\mathcal L_2 W+\cdots.
\end{aligned}
\end{equation}
The omitted terms contain at most first derivatives of the metric functions. This form applies in the interior, $r>0$ and $0<\theta<\pi/2$, with boundary conditions imposed separately. The two remaining Einstein equation combinations, $\mathcal E^r{}_\theta$ and $\mathcal E^r{}_r-\mathcal E^\theta{}_\theta$, can be used as constraint checks.

In the dimensionless numerical coordinates with $\mu=1$, we introduce the regularized variables $w$ and $\psi$,
\begin{equation}
 W=\frac{w}{(1+r)^2},
 \qquad
 \phi=\frac{r^k\sin^k\theta}{(1+r)^{k+2}}\psi .
\end{equation}
The first relation facilitates imposing the asymptotic $r^{-3}$ decay of $W$ at spatial infinity. The second relation factors out the regular factor $r^k\sin^k\theta$ of $\phi$ near the origin and the rotation axis, while the additional factor $(1+r)^{-2}$ suppresses potentially divergent contributions to the Komar integrals.
For the fields $\mathcal F\in\{f,g,h,w,\psi\}$, regularity on the rotation axis and equatorial reflection symmetry give, respectively,
\begin{align}
 \partial_\theta\mathcal F=0,\quad h=1,
 &\qquad \theta=0,\pi,\\
 \partial_\theta\mathcal F=0,
 &\qquad \theta=\pi/2.
\end{align}
The condition $h=1$ on the rotation axis prevents a conical singularity. At spatial infinity, $f,g,h\to1$ and $w,\psi\to0$. Regularity at the origin requires
\begin{equation}
\begin{aligned}
 \partial_r f=\partial_r g=\partial_r h&=0,\qquad h=1,\\
 \partial_r w&=2w,\qquad \partial_r\psi=(k+2)\psi.
\end{aligned}
\end{equation}

We discretize the field equations with a pseudospectral method and solve them by Newton--Raphson iteration~\cite{fernandesNewApproachCode2023}. The coordinate transformation $x=(r-L)/(r+L)$ compactifies the radial domain $r\in[0,\infty)$ to $x\in[-1,1)$, where $L>0$ is the radial compactification scale~\cite{Huang:2024gtu,Kunz:2019bhm}. We expand all five fields in the same spectral basis,
\begin{equation}
 \mathcal F(x,\theta)=\sum_{i=0}^{N_r-1}\sum_{j=0}^{N_\theta-1}
   \alpha_{ij}^{(\mathcal F)}T_i(x)\cos(2j\theta),
 \qquad \mathcal F\in\{f,g,h,w,\psi\}.
\end{equation}
Here $T_i(x)=\cos(i\arccos x)$ are Chebyshev polynomials, and $N_r$ and $N_\theta$ are the numbers of radial and angular basis functions, respectively. After factoring out $\sin^k\theta$, $\psi$ is even under reflection across both the rotation axis and the equatorial plane, so it uses the same cosine basis as the metric variables.

From the numerical solution, we extract the ADM mass $M$ and angular momentum $J$ from the asymptotic expansions of the metric components at spatial infinity,
\begin{align}
 g_{tt}&=-f+\frac{g}{f}W^2r^2\sin^2\theta
 =-1+\frac{2M}{r}+\mathcal O(r^{-2}),\\
 g_{t\varphi}&=-\frac{g}{f}Wr^2\sin^2\theta
 =-\frac{2J}{r}\sin^2\theta+\mathcal O(r^{-2}).
\end{align}
The dimensionless spin is $\chi=J/M^2$. The stationary and axial Killing vector fields $(\partial_t)^\mu$ and $(\partial_\varphi)^\mu$ correspond to the Komar mass and angular momentum, respectively, with the volume integrals given by
\begin{align}
 M_{\rm K}&=-4\pi\int_0^\infty\!\dd r\int_0^\pi\!\dd\theta\,
 \frac{g^{3/2}h}{f}\left[\mu^2-\frac{2\omega(\omega-kW)}{f}\right]
 \phi^2r^2\sin\theta,\\
 J_{\rm K}&=4\pi\int_0^\infty\!\dd r\int_0^\pi\!\dd\theta\,
 \frac{g^{3/2}h}{f^2}k(\omega-kW)\phi^2r^2\sin\theta .
\end{align}
To characterize the stellar size, we define $r_{99}$ as the coordinate radius of the surface enclosing $99\%$ of the Komar mass and compute its equatorial circumferential radius $R_{99}$,
\begin{align}
 0.99M_{\rm K}&=-4\pi\int_0^{r_{99}}\!\dd r\int_0^\pi\!\dd\theta\,
 \frac{g^{3/2}h}{f}\left[\mu^2-\frac{2\omega(\omega-kW)}{f}\right]
 \phi^2r^2\sin\theta,\\
 R_{99}&=\sqrt{g_{\varphi\varphi}(r_{99},\pi/2)}
 =r_{99}\sqrt{\frac{g(r_{99},\pi/2)}{f(r_{99},\pi/2)}}.
\end{align}
The corresponding compactness is $\mathcal C=M/R_{99}$. We express the parameters of the background solutions in units set by the scalar-field mass $\mu$, as $\omega/\mu$, $M\mu$, and $J\mu^2$. Orbital radii and imaging scales use the ADM mass $M$ of each configuration as the unit of length, with $r/M$ denoting the quasi-isotropic coordinate radius and $R_{99}/M$ denoting the stellar size defined by the circumference. The ergoregion is the region with $g_{tt}>0$, bounded by $g_{tt}=0$. We use $g_{tt}=-f+(g/f)r^2W^2$ on the equatorial plane to check whether the ergoregion intersects it.

\begin{figure}[!ht]
    \centering
    \includegraphics[width=\linewidth]{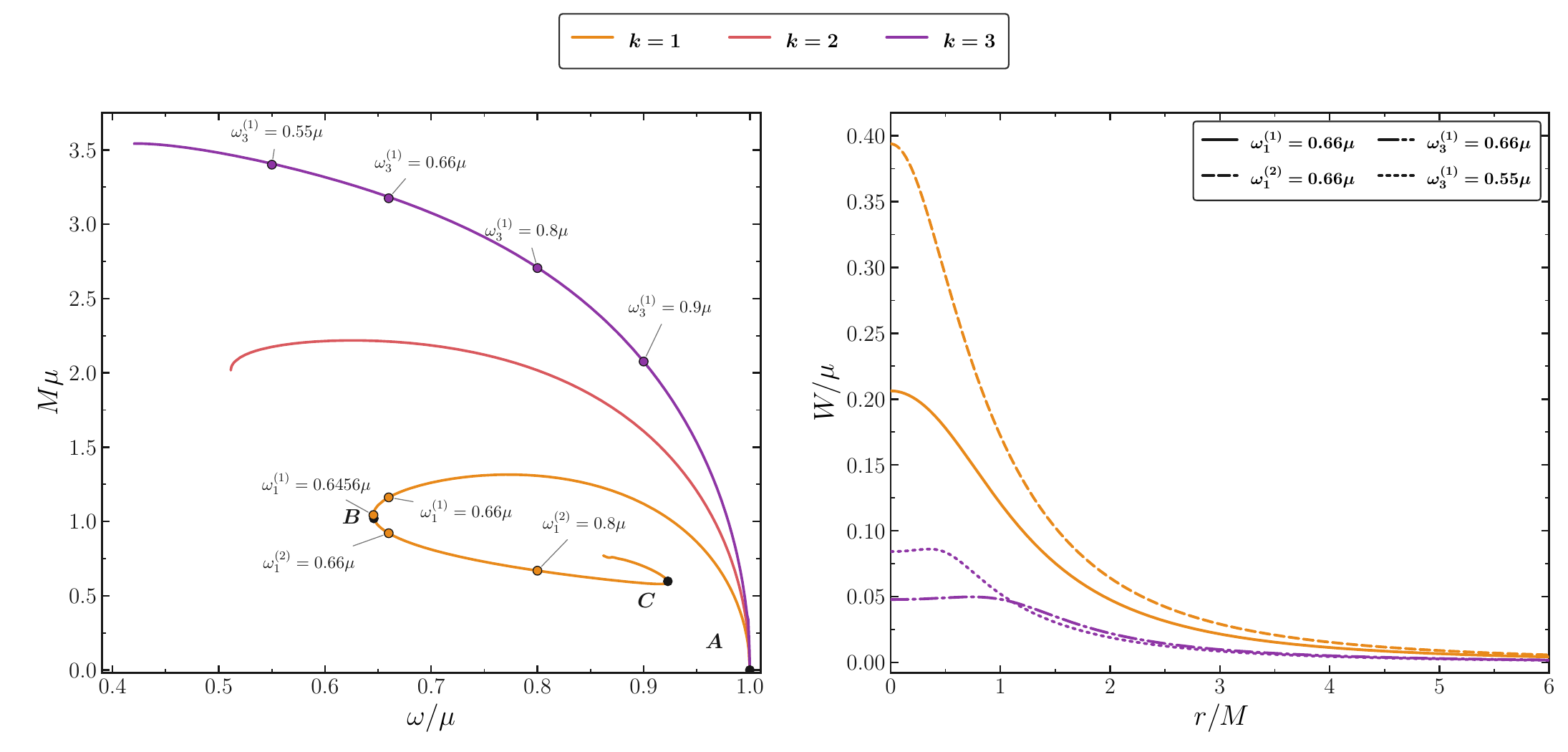}
    \caption{Background solution families and the frame-dragging function. The left panel shows $M\mu$ as a function of $\omega/\mu$ for $k=1,2,3$ (labeled $m$ in the figure) in orange, red, and purple, respectively. Point $A$ is the vacuum limit, $B$ and $C$ are frequency turning points, and the marked configurations are the imaging sample. The right panel shows $W/\mu$ as a function of $r/M$. The solid and dashed orange curves show the first and second branches at $\omega/\mu=0.66$ for $k=1$, and the dash-dotted and dotted purple curves show first-branch $k=3$ configurations at $\omega/\mu=0.66$ and $0.55$, respectively.}
    \label{fig:background}
\end{figure}

Figure~\ref{fig:background} shows the mass-frequency curves of the background families and the frame-dragging function for selected configurations. Taking $k=1$ as an example, the first branch runs from the vacuum limit $A$ to the frequency turning point $B$, the second from $B$ to the next turning point $C$, and the third beyond $C$. The marked points correspond to the imaging sample in Table~\ref{tab:sample}. The right panel shows the radial dependence of $W$ for selected configurations. From $g_{t\varphi}=-Wg_{\varphi\varphi}$, the plotted values $W>0$ indicate that inertial frames are dragged in the direction of increasing $\varphi$.

\begin{figure}[!ht]
    \centering
    \includegraphics[width=0.9\linewidth]{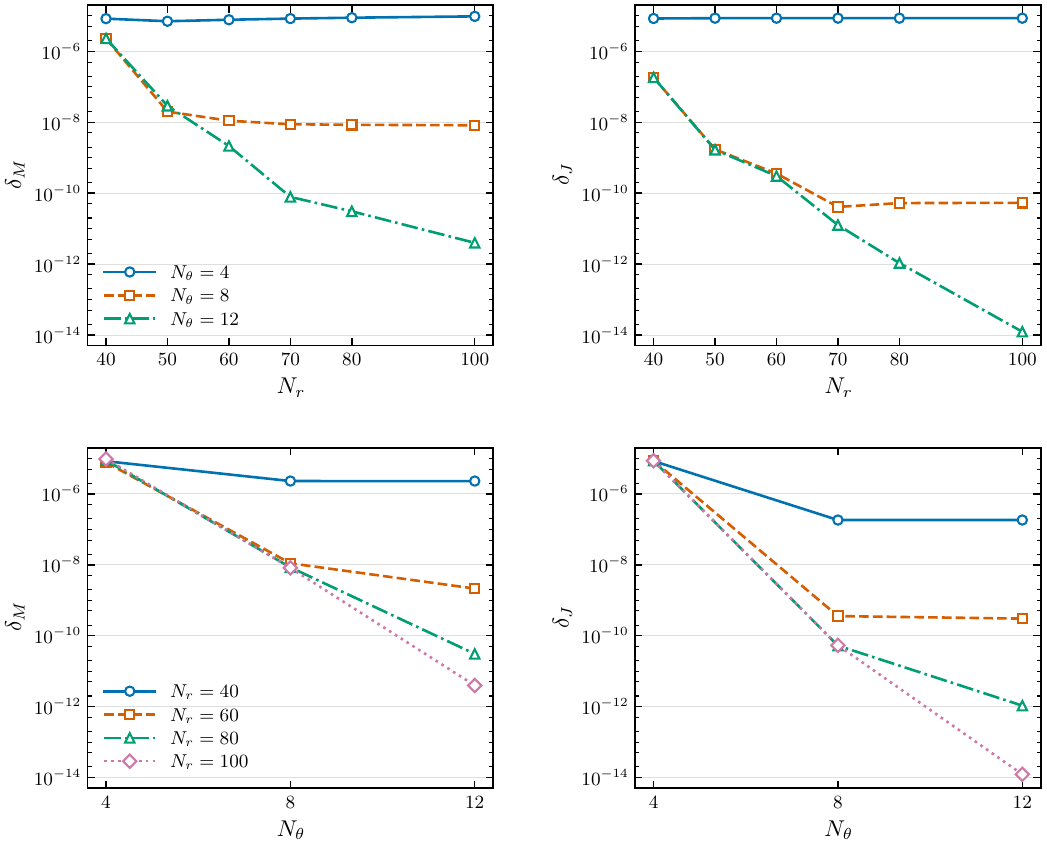}
    \caption{Relative differences between the ADM and Komar mass (left column) and angular momentum (right column) for $\omega_1^{(1)}/\mu=0.66$. The top row varies $N_r$ at fixed $N_\theta=4,8,12$, and the bottom row varies $N_\theta$ at fixed $N_r=40,60,80,100$. Both rows use the same resolution scan. The vertical axes are logarithmic, and lines connect the computed points.}
    \label{fig:charges}
\end{figure}

For asymptotically flat spacetimes, the ADM and Komar definitions give the same mass and angular momentum. To check the numerical accuracy of the background solutions by comparing the two evaluations, we define the relative differences
\begin{equation}
 \delta_M=\frac{|M-M_{\rm K}|}{|M|},
 \qquad
 \delta_J=\frac{|J-J_{\rm K}|}{|J|}.
\end{equation}
For the configuration $\omega_1^{(1)}/\mu=0.66$, we fix the frequency and the radial compactification scale $L\mu=0.77535620$ and solve the field equations independently on eighteen spectral grids formed by six radial resolutions, $N_r=40,50,60,70,80,100$, and three angular resolutions, $N_\theta=4,8,12$. Figure~\ref{fig:charges} shows how $\delta_M$ and $\delta_J$ vary with resolution.

\subsection{Derivation and radial stability of equatorial circular orbits}\label{app:orbits}

For these background solutions, we follow Ref.~\cite{delgadoEquatorialTimelike2022} to find equatorial timelike circular orbits and light rings. Let $\dot x^\mu=\dd x^\mu/\dd\lambda$, where $\lambda$ is proper time for timelike particles and an affine parameter for rays. The geodesic Lagrangian and its normalization are
\begin{equation}
 \mathcal L=\tfrac12 g_{\mu\nu}\dot x^\mu\dot x^\nu
 =-\tfrac12\delta_{\rm geo},
\end{equation}
Here $\delta_{\rm geo}=1$ for timelike geodesics and $0$ for null geodesics. From the canonical momentum $p_\mu=g_{\mu\nu}\dot x^\nu$ and the stationarity and axial symmetry of the spacetime, we obtain the conserved energy $\varepsilon=-p_t$ and axial angular momentum $l=p_\varphi$. For timelike particles, both quantities are per unit rest mass. Solving for the corresponding coordinate velocities gives
\begin{equation}
 \dot t=\frac{g_{\varphi\varphi}\varepsilon+g_{t\varphi}l}{D},
 \qquad
 \dot\varphi=-\frac{g_{t\varphi}\varepsilon+g_{tt}l}{D},
 \qquad D=g_{t\varphi}^2-g_{tt}g_{\varphi\varphi}.
\end{equation}
Equation~\eqref{eq:metric} gives $D=gr^2\sin^2\theta$, which is positive at $r>0$ and $\sin\theta\ne0$.

Equatorial reflection symmetry allows us to restrict geodesics to $\theta=\pi/2$ with $\dot\theta=p_\theta=0$. Substitution into the normalization condition gives the radial equation
\begin{equation}
 g_{rr}\dot r^2=\mathcal R(r;\varepsilon,l)=-\delta_{\rm geo}
   +\frac{g_{\varphi\varphi}\varepsilon^2+2g_{t\varphi}\varepsilon l+g_{tt}l^2}{D}.
\end{equation}
A circular orbit of radius $r_c$ satisfies $\mathcal R(r_c;\varepsilon,l)=0$ and $\partial_r\mathcal R(r_c;\varepsilon,l)=0$. In terms of the angular velocity $\Omega=\dot\varphi/\dot t$, the circular-orbit conditions become
\begin{align}
 \dot t^{\,2}\left(g_{tt}+2g_{t\varphi}\Omega+g_{\varphi\varphi}\Omega^2\right)
   &=-\delta_{\rm geo},\\
 \partial_r g_{tt}+2\Omega\,\partial_r g_{t\varphi}
   +\Omega^2\partial_r g_{\varphi\varphi}&=0.
\end{align}
The first equation gives the allowed angular-velocity interval $[\Omega_-,\Omega_+]$ for causal circular motion, where
\begin{equation}
 \Omega_\pm=\frac{-g_{t\varphi}\pm\sqrt D}{g_{\varphi\varphi}} .
\end{equation}
Timelike angular velocities lie in the interior of the interval, and null circular motion takes the endpoint values. For the configurations studied here, with $W>0$, we have $\Omega_-=0$ at the static limit $g_{tt}=0$ and $\Omega_->0$ inside the ergoregion, where $g_{tt}>0$. All causal circular motion within the ergoregion therefore has positive angular velocity.

The second equation gives the angular velocities of circular geodesics. For $\partial_r g_{\varphi\varphi}\ne0$, we introduce the discriminant $\mathcal D$ and obtain
\begin{equation}
 \Omega^*_\pm=\frac{-\partial_r g_{t\varphi}\pm\sqrt{\mathcal D}}{\partial_r g_{\varphi\varphi}},
 \qquad
 \mathcal D=(\partial_r g_{t\varphi})^2-\partial_r g_{tt}\,\partial_r g_{\varphi\varphi}.
\end{equation}
Timelike circular orbits require $\mathcal D\geq0$ and $\Omega_-<\Omega^*_\pm<\Omega_+$. An equatorial light ring occurs when the angular velocity of a circular geodesic reaches an endpoint of the causal interval. At large radii, $\Omega^*_+>0$ and $\Omega^*_-<0$ correspond to prograde and retrograde motion, respectively, and we retain the same branch labels when continuing inward. For the imaging sample, the two branches merge at $\mathcal D=0$, which sets the inner limit for the existence of timelike circular orbits, so the innermost circular orbit (ICO) satisfies $\mathcal D(r_{\rm ICO})=0$.

At fixed $\varepsilon$ and $l$, radial stability is determined by the second radial derivative of $\mathcal R$ at $r_c$. An orbit is radially stable if $\partial_r^2\mathcal R(r_c;\varepsilon,l)<0$. A circular orbit satisfying $\partial_r^2\mathcal R(r_c;\varepsilon,l)=0$ is a marginally stable circular orbit (MSCO). Identifying the innermost stable circular orbit (ISCO) also requires checking all radial intervals containing stable circular orbits. For a Kerr black hole, the MSCO on each equatorial branch coincides with its ISCO. To compute the emissivity of the Kerr comparison disk, we convert the Boyer--Lindquist radius of the prograde ISCO to the exterior quasi-isotropic radius using $r_{\rm BL}=r+M+(M^2-a^2)/(4r)$, where $a=J/M$.

\begin{figure}[!ht]
    \centering
    \includegraphics[width=\linewidth]{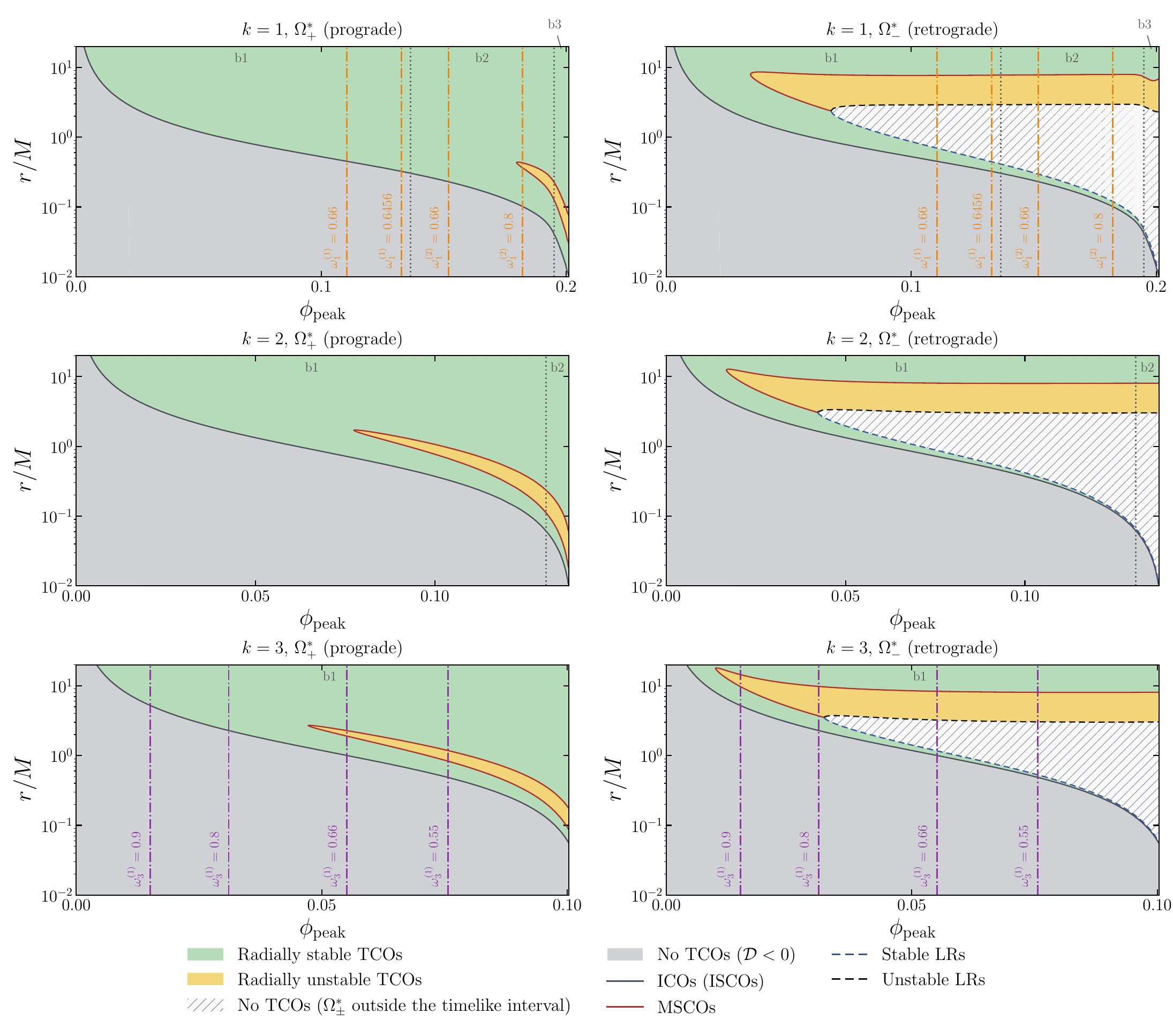}
    \caption{Existence and radial stability of equatorial timelike circular orbits for different $k$ (rows). The prograde (left) and retrograde (right) branches are continued inward from large radii. The horizontal axis $\phi_{\rm peak}$ gives each solution's peak scalar-field amplitude. Green and yellow indicate radial stability and instability, respectively. Gray marks the region inside the ICO, and hatching indicates where the timelike condition fails. Vertical dotted lines separate background solution branches, and dash-dotted lines mark the imaging configurations.}
    \label{fig:orbitdomains}
\end{figure}

Figure~\ref{fig:orbitdomains} compares the ranges of existence and radial stability of prograde and retrograde timelike circular orbits in background solutions with different $k$, using the maximum scalar-field amplitude $\phi_{\rm peak}$ of each solution to label the configuration. In the imaging sample, the prograde circular orbits used for the disk flow extend inward to the ICO. The ICO radii are given in Table~\ref{tab:sample}, and the MSCO and light-ring radii in Table~\ref{tab:orbit-radii}.

\begin{table*}[!ht]\centering
\caption{Radii of equatorial marginally stable circular orbits (MSCOs) and light rings (LRs) for the imaging configurations, all expressed as quasi-isotropic coordinate radii in units of $M$. Superscripts $+$ and $-$ label prograde and retrograde branches, and subscripts s and u indicate radial stability and instability. A dash indicates that the corresponding orbit was not found in the search interval $10^{-3}\leq r/M\leq22$. ICO radii are listed in Table~\ref{tab:sample}.}\label{tab:orbit-radii}
\small\renewcommand{\arraystretch}{1.1}
\begin{tabular*}{\textwidth}{@{\extracolsep{\fill}}cccccc@{}}
\toprule
Configuration & $\omega/\mu$ & $r^+_{\rm MSCO}/M$ & $r^-_{\rm MSCO}/M$ & $r^-_{\rm LR,s}/M$ & $r^-_{\rm LR,u}/M$\\
\midrule
\multirow{2}{*}{$\omega_1^{(1)}/\mu$} & 0.6600 & --- & 7.666 & 0.6951 & 2.902\\
                                 & 0.6456 & --- & 7.732 & 0.4460 & 2.916\\
\midrule
\multirow{2}{*}{$\omega_1^{(2)}/\mu$} & 0.6600 & --- & 7.809 & 0.2957 & 2.936\\
                                 & 0.8000 & $0.3624,\ 0.4286$ & 7.926 & 0.1200 & 2.970\\
\midrule
\multirow{4}{*}{$\omega_3^{(1)}/\mu$} & 0.9000 & --- & $9.749,\ 14.46$ & --- & ---\\
                                 & 0.8000 & --- & $3.697,\ 9.789$ & --- & ---\\
                                 & 0.6600 & $1.900,\ 2.277$ & 8.329 & 1.170 & 3.230\\
                                 & 0.5500 & $0.8322,\ 1.181$ & 8.052 & 0.5288 & 3.043\\
\bottomrule
\end{tabular*}
\end{table*}

\section{Numerical search for fundamental photon orbits, linear stability, and screen matching}\label{app:matching}

We set the conserved photon energy to $E_\gamma=1$. Ray tracing uses the mass $M$ of the background spacetime as the unit of length, so the radial coordinate $r$ is already normalized by $M$. In this appendix we use dimensionless quantities and continue to denote the normalized variables by $r$, $p_r$, and $p_\theta$.

\subsection{Search for FPOs}\label{app:return-map}

The stationarity and axial symmetry of the spacetime allow us to eliminate the cyclic coordinates $t$ and $\varphi$. The reduced null-geodesic Hamiltonian is
\begin{equation}
 \mathcal H_\eta(r,\theta,p_r,p_\theta)
 =\frac{1}{2}\left[g^{rr}p_r^2+g^{\theta\theta}p_\theta^2
 +V_\eta(r,\theta)\right]=0,
 \qquad
 V_\eta\equiv g^{tt}-2\eta g^{t\varphi}+\eta^2g^{\varphi\varphi}.
 \label{eq:FPO_reduced_Hamiltonian}
\end{equation}
Motion in the meridional plane obeys
\begin{equation}
 \dot{q}^{\,a}=\frac{\partial\mathcal H_\eta}{\partial p_a},
 \qquad
 \dot{p}_a=-\frac{\partial\mathcal H_\eta}{\partial q^{\,a}},
 \qquad q^{\,a}\in\{r,\theta\},
 \label{eq:FPO_Hamilton_equations}
\end{equation}
Here a dot denotes differentiation with respect to the normalized affine parameter $\lambda$. The periodicity of an FPO is defined in this reduced phase space, allowing $t$ and $\varphi$ to take different values after one period.

At fixed $\eta$, the reduced Hamiltonian $\mathcal H_\eta$ defines the oriented equatorial Poincaré section
\begin{equation}
 \Sigma_\eta^+=\left\{(r,\theta,p_r,p_\theta):
 \mathcal H_\eta=0,\quad \theta=\frac{\pi}{2},\quad p_\theta>0\right\}.
 \label{eq:FPO_section}
\end{equation}
We use
\begin{equation}
 \boldsymbol z=(r,p_r)^{\mathsf T}
 \label{eq:FPO_section_coordinates}
\end{equation}
as coordinates on this two-dimensional section. At fixed $\eta$, let $\mathcal R_\eta$ be the return map generated by the reduced Hamiltonian dynamics,
\begin{equation}
 \begin{aligned}
  \mathcal R_\eta:\quad \Sigma_\eta^+
  &\longrightarrow \Sigma_\eta^+,\\
  \boldsymbol z_i
  &\longmapsto \boldsymbol z_{i+1},
 \end{aligned}
 \label{eq:FPO_return_map}
\end{equation}
where $\boldsymbol z_{i+1}$ is the next intersection with $\Sigma_\eta^+$ in the direction of integration.

An FPO corresponds to a periodic point $\boldsymbol z_\ast$ of the return map satisfying
\begin{equation}
 \mathcal R_\eta^{n}(\boldsymbol z_\ast)=\boldsymbol z_\ast,
 \label{eq:FPO_periodicity}
\end{equation}
Here $n$ is the number of crossings of the equatorial section with $p_\theta>0$ in one primitive period. For periodic orbits that cross the equatorial plane transversely, the crossing directions alternate, so $m_{\rm eq}=2n$. To simplify the search, we set the initial momentum to $p_r=0$, specify $n$, and scan the initial radius $r_0$. We use the approximate solution $\boldsymbol z_\ast=(r_0,0)^{\mathsf T}$ from the scan as a starting point for Newton iteration, refining it until Eq.~\eqref{eq:FPO_periodicity} holds within the numerical tolerance. This restriction on the initial conditions can exclude some FPOs with odd parity under equatorial reflection, such as the orbits shown in Ref.~\cite{cunhaFundamentalPhotonOrbits2017}.

\subsection{Linear stability of the Poincaré return map}\label{app:fpo-stability}

If an FPO returns to the section $n$ times per primitive period, the full-period return map is $\mathcal F=\mathcal R_\eta^{n}$ and its fixed point is $\boldsymbol z_\ast=(r_0,0)^{\mathsf T}$. To determine the linear stability of this fixed point, we introduce a small perturbation $\delta\boldsymbol z$ and expand the return map as
\begin{equation}
 \mathcal F(\boldsymbol z_\ast+\delta\boldsymbol z)
 =\mathcal F(\boldsymbol z_\ast)
 +\mathsf J\,\delta\boldsymbol z
 +\mathcal O\!\left(\lVert\delta\boldsymbol z\rVert^2\right),
 \qquad
 \mathsf J=\left.\frac{\partial\mathcal F}{\partial\boldsymbol z}\right|_{\boldsymbol z_\ast}.
 \label{eq:FPO_monodromy}
\end{equation}

For each perturbed section point $\boldsymbol z_\ast+\delta\boldsymbol z=(r_0+\delta z_1,\delta z_2)^{\mathsf T}$, we determine the polar momentum $p_\theta$ by requiring
\begin{equation}
 \left(r_0+\delta z_1,\frac{\pi}{2},\delta z_2,p_\theta\right)
 \in\Sigma_\eta^+.
 \label{eq:FPO_perturbed_constraint}
\end{equation}
This condition imposes the null constraint on the initial data and selects the positive root for $p_\theta$. We then integrate the reduced Hamilton equations for each perturbed initial condition until the $n$th return to $\Sigma_\eta^+$ to obtain $\mathcal F(\boldsymbol z_\ast+\delta\boldsymbol z)$. This allows the Jacobian to be computed by finite differences,
\begin{equation}
 \mathsf{J}_{ij}\simeq
 \frac{\mathcal F_i(\boldsymbol z_\ast+h_j\boldsymbol e_j)
 -\mathcal F_i(\boldsymbol z_\ast-h_j\boldsymbol e_j)}{2h_j},
 \qquad i,j\in\{1,2\},
 \label{eq:FPO_map_jacobian}
\end{equation}
Here $\boldsymbol e_j$ is the unit vector along the $j$th section coordinate and $h_j$ is the corresponding dimensionless perturbation amplitude. In principle, the two independent perturbations $(\delta z_1,0)$ and $(0,\delta z_2)$ suffice to determine the Jacobian. To reduce sensitivity to the perturbation direction and numerical noise, we sample several pairs of linearly independent random directions near the fixed point. We use each pair to estimate the Jacobian in the same $(z_1,z_2)$ coordinate basis and average the estimates.

For the exact Hamiltonian flow, the return map preserves the area element $\dd z_1\wedge\dd z_2=\dd r\wedge\dd p_r$, so $\det\mathsf J=1$. Its eigenvalues are the nontrivial Floquet multipliers of the orbit and are reciprocals of each other. With $b=\tfrac12\operatorname{tr}\mathsf J$, we obtain
\begin{equation}
 \Lambda_\pm=b\pm\sqrt{b^2-1},
 \qquad \Lambda_+\Lambda_-=1.
 \label{eq:FPO_stability_multipliers}
\end{equation}
For $|b|<1$, the multipliers are a complex-conjugate pair on the unit circle, $\Lambda_\pm=e^{\pm i\nu}$ with $\cos\nu=b$. The fixed point is elliptic and the orbit is linearly stable. For $|b|>1$, the multipliers are real reciprocals, one with modulus greater than $1$. The fixed point is hyperbolic and the orbit is linearly unstable. For $|b|=1$, both multipliers are $+1$ or both are $-1$. This degenerate case may correspond to a stability transition and requires separate analysis. At a hyperbolic fixed point, the Jacobian has two real eigendirections, the stable direction $\boldsymbol v_s$ and the unstable direction $\boldsymbol v_u$, satisfying
\begin{equation}
 \mathsf J\boldsymbol v_s=\Lambda_s\boldsymbol v_s,
 \qquad
 \mathsf J\boldsymbol v_u=\Lambda_u\boldsymbol v_u,
 \qquad
 0<|\Lambda_s|<1<|\Lambda_u|,
 \qquad \Lambda_s\Lambda_u=1.
 \label{eq:FPO_stable_unstable_directions}
\end{equation}
Both right eigenvectors are normalized to $\lVert\boldsymbol v_s\rVert_2=\lVert\boldsymbol v_u\rVert_2=1$. Over one primitive period, the linearized return map contracts perturbations along $\boldsymbol v_s$ and amplifies perturbations along $\boldsymbol v_u$.

\begin{figure}[!ht]
    \centering
    \includegraphics[width=\linewidth]{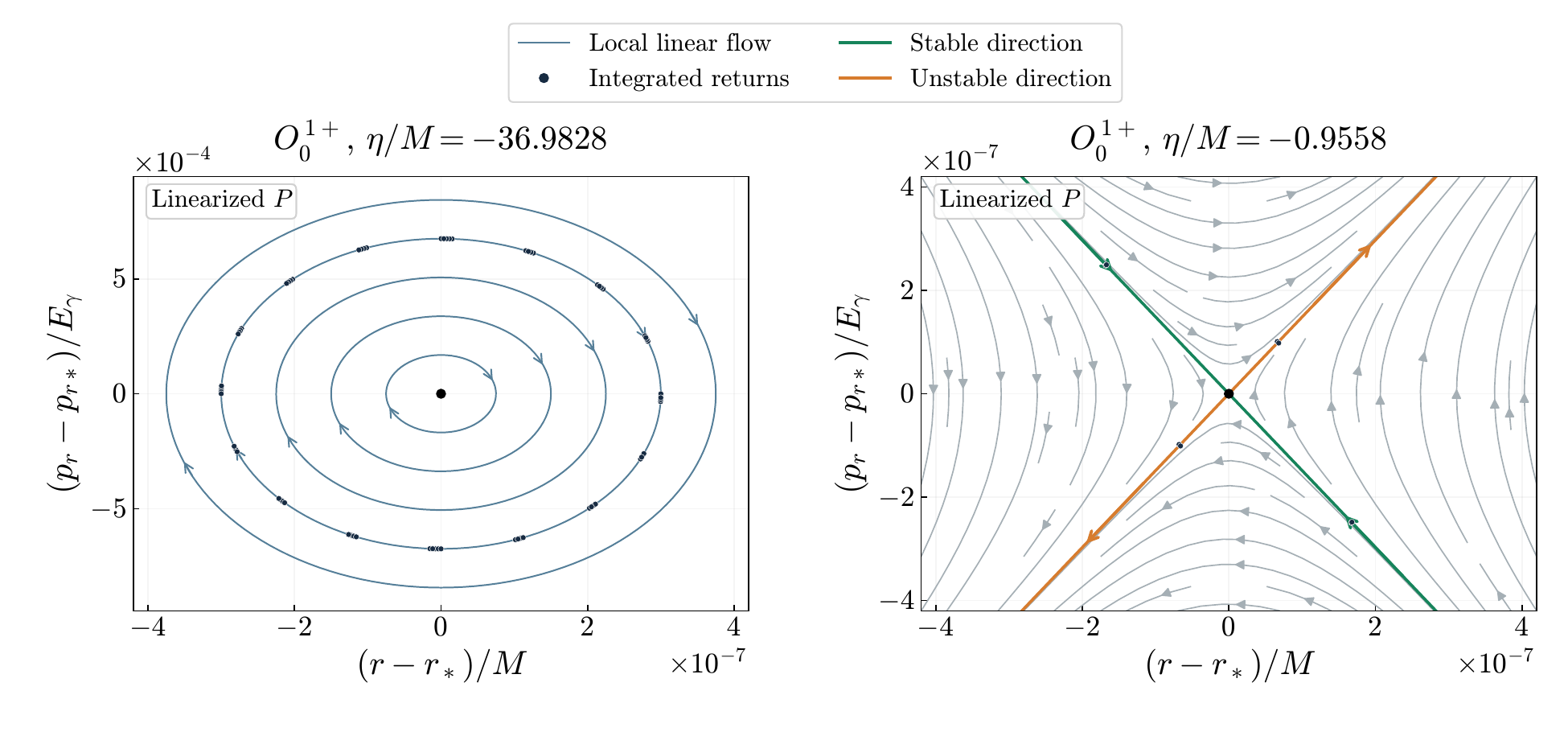}
    \caption{Local dynamics of $\Oone$ orbits near fixed points on the Poincaré section. The left panel shows an elliptic fixed point at $\eta/M=-36.9828$. The right panel shows a hyperbolic fixed point at $\eta/M=-0.9558$, with the stable and unstable directions in green and orange, respectively. Curves represent the local linear flow, and points are returns from numerical integration. The coordinates are dimensionless displacements from the fixed point, with scale factors indicated on the axes.}
    \label{fig:flows}
\end{figure}

Figure~\ref{fig:flows} compares the linearized dynamics near an elliptic (left) and a hyperbolic (right) fixed point of the $\Oone$ family with return points obtained by numerical integration. The numerical returns lie along ellipses in the left panel and along hyperbolas in the right panel, consistent with the linearized map. In the right panel, green marks the stable direction $\boldsymbol v_s$ and orange marks the unstable direction $\boldsymbol v_u$.

Finite differences introduce numerical error, whereas the linear approximation omits higher-order nonlinear terms. Appendix~\ref{app:fpo-errors} checks the errors in both approximations.

\subsection{Matching screen directions to periodic points}\label{app:screen-matching}

Following Ref.~\cite{Grover:2017mhm}, we describe the invariant manifolds of hyperbolic FPOs using periodic points on the Poincaré section. If an orbit returns to the section $n$ times per primitive period, its periodic point $\boldsymbol z_\ast$ is a fixed point of $\mathcal F=\mathcal R_\eta^n$. For screen matching, the return map is iterated in the direction of backward integration from the observer. The stable and unstable manifolds are defined by
\begin{align}
 W^s(\boldsymbol z_\ast)
 &=
 \left\{\boldsymbol z:
 \lim_{k\to\infty}\mathcal F^{\,k}(\boldsymbol z)
 =\boldsymbol z_\ast\right\},
 \label{eq:FPO_stable_manifold}\\
 W^u(\boldsymbol z_\ast)
 &=
 \left\{\boldsymbol z:
 \lim_{k\to\infty}\mathcal F^{-k}(\boldsymbol z)
 =\boldsymbol z_\ast\right\}.
 \label{eq:FPO_unstable_manifold}
\end{align}
At the fixed point, the two manifolds are tangent to the stable and unstable eigenvectors $\boldsymbol v_s$ and $\boldsymbol v_u$ in Eq.~\eqref{eq:FPO_stable_unstable_directions}, respectively. Their local form is therefore
\begin{equation}
 W_{\rm loc}^{s,u}:
 \qquad
 \boldsymbol z
 =\boldsymbol z_\ast+\epsilon\boldsymbol v_{s,u}
 +\mathcal O(\epsilon^2).
 \label{eq:FPO_local_manifolds}
\end{equation}
Near the hyperbolic fixed point $\boldsymbol z_\ast$, the stable and unstable directions determine how a ray approaches and leaves the FPO, respectively (right panel of Fig.~\ref{fig:flows}). To choose the neighborhood radius $\delta$ for the linear approximation, we perturb the fixed point along and near these two directions and test the linearized return map, as described in Appendix~\ref{app:fpo-errors}. The resulting radius defines the matching disk on the section,
\begin{equation}
 U=\left\{\boldsymbol z:\lVert\boldsymbol z-\boldsymbol z_\ast\rVert_2<\delta\right\}.
 \label{eq:FPO_screen_neighborhood}
\end{equation}

We search directly for screen directions whose backward-traced rays approach the selected FPO. Since the orbit is selected at fixed $\eta$ and return count $n$, the screen search is restricted to the curve $\gamma_\eta$ of directions with the same $\eta$. Let $\Gamma_\eta$ be the subset of those directions whose backward-traced rays intersect $\Sigma_\eta^+$. We define the map from a screen direction to the first intersection of its ray with the section,
\begin{equation}
 \begin{aligned}
  \mathcal P:\quad \Gamma_\eta &\longrightarrow \Sigma_\eta^+,\\
  \gamma_\eta(s) &\longmapsto \boldsymbol z_0,
 \end{aligned}
 \label{eq:FPO_screen_projection}
\end{equation}
where $\boldsymbol z_0$ is the first crossing of the backward-traced ray with $p_\theta>0$. The return map $\mathcal R_\eta$ generates the subsequent intersections, so the section coordinates at crossing $k+1$ of this kind are
\begin{equation}
 \boldsymbol z_k(s)
 =\mathcal R_\eta^{k}\left[\mathcal P\left(\gamma_\eta(s)\right)\right]
 \equiv\mathcal T_k\left(\gamma_\eta(s)\right),
 \qquad k=0,1,2,\ldots.
 \label{eq:FPO_screen_section_map}
\end{equation}
We choose a reference ray that enters $U$, with screen direction $\gamma_\eta(s_{\rm ref})$, and identify the crossing index at which it first enters $U$,
\begin{equation}
 k_\ast=\min\left\{k\geq0:\boldsymbol z_k(s_{\rm ref})\in U\right\}.
\end{equation}
We hold $k_\ast$ fixed when searching for a root among nearby screen directions and decompose the section displacement as
\begin{equation}
 \Delta\boldsymbol z_{k_\ast}(s)
 =\mathcal T_{k_\ast}\left(\gamma_\eta(s)\right)-\boldsymbol z_\ast
 =a_s(s)\boldsymbol v_s+a_u(s)\boldsymbol v_u.
 \label{eq:FPO_section_displacement}
\end{equation}

\begin{figure}[!ht]
    \centering
    \includegraphics[width=\linewidth]{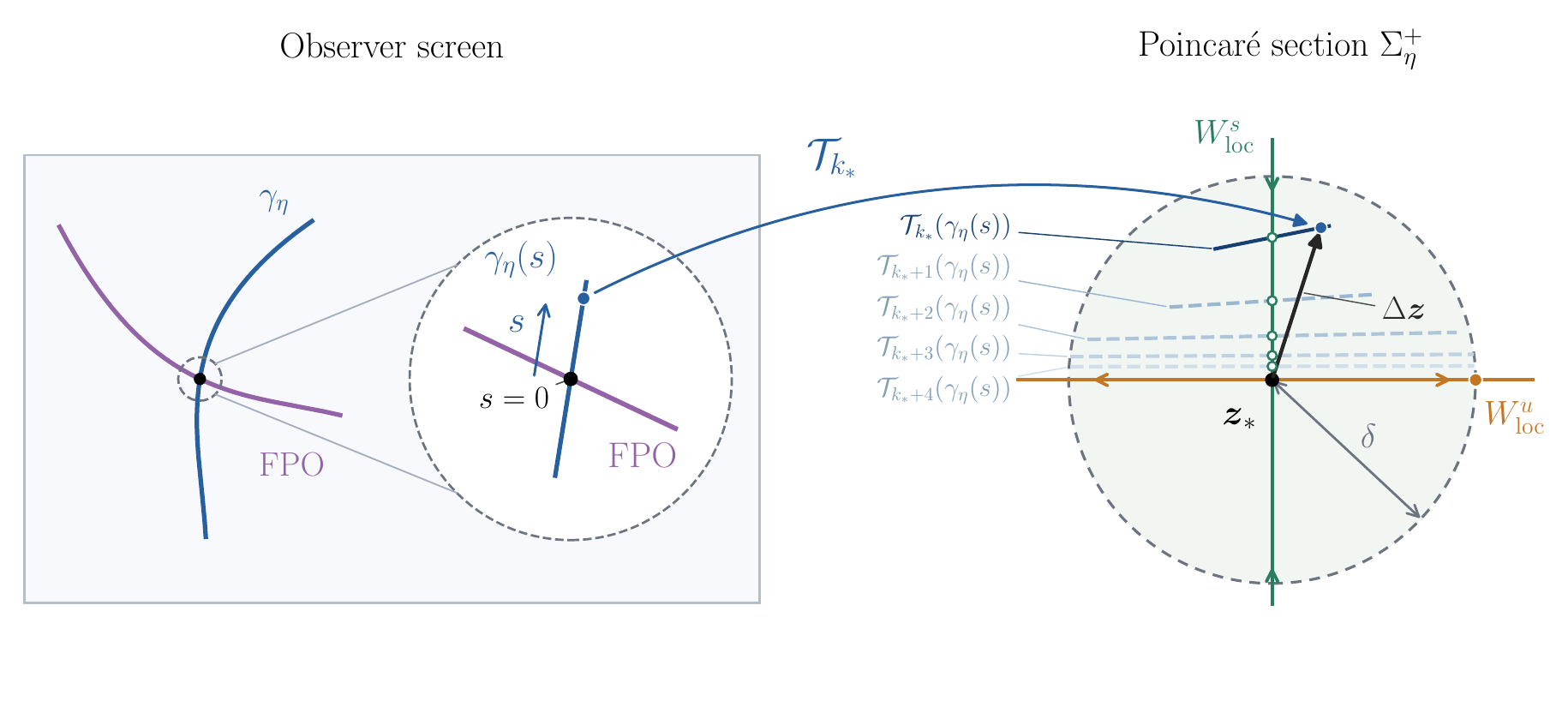}
    \caption{Mapping from a constant-$\eta$ screen curve to the equatorial section. The map $\mathcal T_{k_\ast}=\mathcal R_\eta^{k_\ast}\mathcal P$ maps the screen direction to the blue point on the section, with the black arrow showing its displacement from the periodic point $\boldsymbol z_\ast$ and the dashed circle marking the matching neighborhood.}
    \label{fig:map}
\end{figure}

The unstable left eigenvector $\boldsymbol w_u^{\mathsf T}$ satisfies $\boldsymbol w_u^{\mathsf T}\mathsf J=\Lambda_u\boldsymbol w_u^{\mathsf T}$ with $|\Lambda_u|>1$. With the normalization
\begin{equation}
 \boldsymbol w_u^{\mathsf T}\boldsymbol v_s=0,
 \qquad
 \boldsymbol w_u^{\mathsf T}\boldsymbol v_u=1,
\end{equation}
we extract the unstable component and define the matching residual
\begin{equation}
 \mathcal G_{k_\ast}(s)
 =\boldsymbol w_u^{\mathsf T}\Delta\boldsymbol z_{k_\ast}(s)
 =a_u(s).
 \label{eq:FPO_screen_residual}
\end{equation}
We solve $\mathcal G_{k_\ast}(s)=0$ by Newton iteration in $s$, placing the matched point on the line tangent to the stable manifold at $\boldsymbol z_\ast$. For orbits with large $|\Lambda_u|$, a small offset due to the curvature of the manifold can grow rapidly over subsequent returns. We therefore iterate the full-period map $\mathcal F$ several times and accept a candidate direction only if a section point comes within a prescribed tolerance of $\boldsymbol z_\ast$. If this check fails, we repeat Newton iteration at crossing $k_\ast+1$ using the periodic point and stable tangent for the corresponding orbital phase, repeating the procedure at $k_\ast+2$ if necessary. The effect of manifold curvature is smaller closer to the orbit. We apply the same acceptance criterion after each rematch. This refinement requires tighter integration tolerances and additional computation time.

\FloatBarrier

\subsection{Error estimates}\label{app:fpo-errors}

\begin{figure}[!ht]
    \centering
    \includegraphics[width=\linewidth]{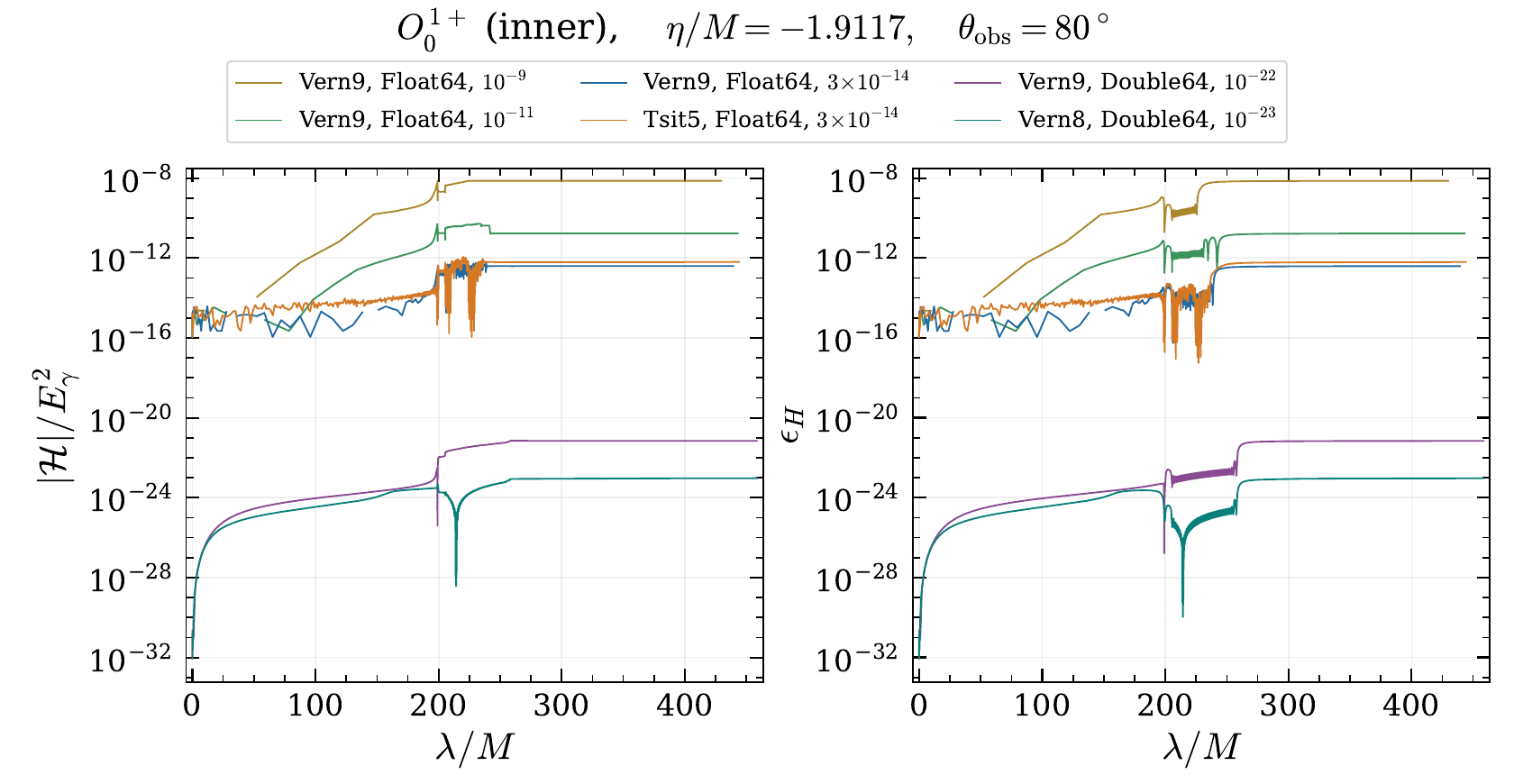}
    \caption{Null constraint along a screen ray matched to the inner $\Oone$ branch at $\eta/M=-1.9117$ and $\theta_{\rm obs}=80^\circ$. The left and right panels show the absolute residual $|\mathcal H|/E_\gamma^2$ and the normalized residual $\epsilon_H$, respectively, as functions of the affine parameter.}
    \label{fig:raycheck}
\end{figure}

We use the inner $\Oone$ branch at $\eta/M=-1.9117$ to test the accuracy of ray integration, the linearized return map, and screen matching. For a ray launched from a fixed screen direction at $\theta_{\rm obs}=80^\circ$, Fig.~\ref{fig:raycheck} shows both the absolute residual of the null constraint, $|\mathcal H|/E_\gamma^2$ with $E_\gamma=1$, and the normalized residual
\begin{align}
 \epsilon_H&=\frac{|2\mathcal H|}{\mathcal D_H},
 \label{eq:ray_normalized_H_error}\\
 \mathcal D_H&=
 Ap_r^2
 +Cp_\theta^2
 +\frac{(1-\eta W)^2}{f}
 +\frac{\eta^2f}{r^2\sin^2\theta\,g},
 \label{eq:ray_H_error_normalization}
\end{align}
Here $A=f/(gh)$ and $C=f/(ghr^2)$. The denominator $\mathcal D_H$ is the sum of the absolute values of the terms in $2\mathcal H$, so $\epsilon_H$ measures the relative constraint residual along the ray. With the \texttt{Vern9} integrator in \texttt{Float64} precision and a tolerance of $3\times10^{-14}$, the maximum residual is $\epsilon_H=3.92\times10^{-13}$. In extended precision (\texttt{Double64}) at a tolerance of $10^{-22}$, the maximum is $\epsilon_H=6.93\times10^{-22}$. We use equal absolute and relative tolerances in each integration.

\begin{figure}[!ht]
    \centering
    \includegraphics[width=\linewidth]{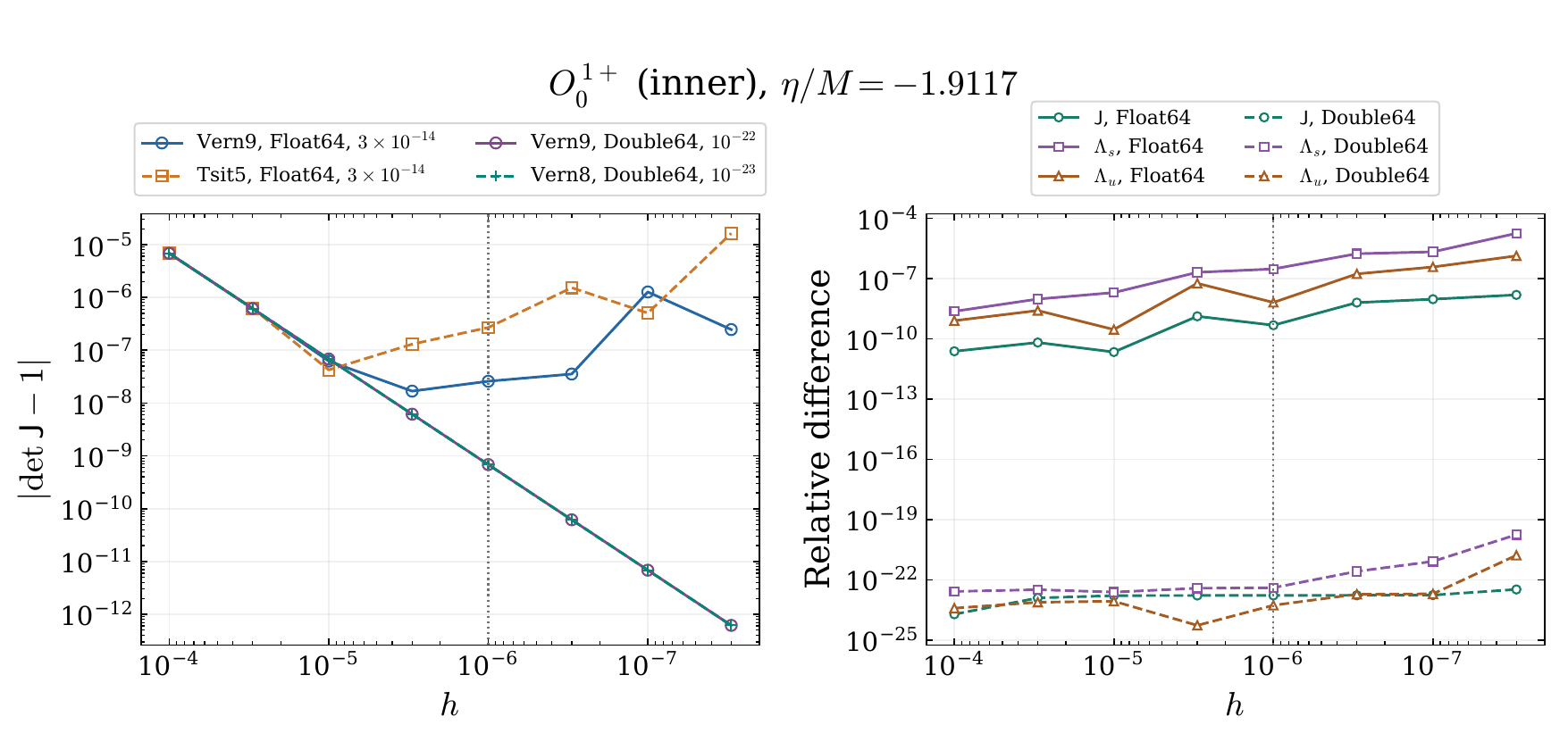}
    \caption{Dependence of the return-map Jacobian on the finite-difference step $h$ for the inner $\Oone$ branch at $\eta/M=-1.9117$. The left panel shows $|\det\mathsf J-1|$. The right panel compares the two integrators at each precision using the corresponding \texttt{Vern9} result as the reference, the Frobenius norm for the Jacobian comparison, and absolute values for the Floquet multiplier comparison. Vertical dotted lines mark $h=10^{-6}$.}
    \label{fig:jaccheck}
\end{figure}

The return map preserves section area, so the determinant of its exact Jacobian is $1$. To test the finite-difference estimate, we vary the step $h$ along the two coordinate axes of the section and compute
\begin{equation}
 \epsilon_J=\left|\det\mathsf J-1\right|.
 \label{eq:FPO_Jacobian_error}
\end{equation}
In Fig.~\ref{fig:jaccheck}, $\epsilon_J$ initially decreases as $h$ decreases. For small steps, the \texttt{Float64} curves turn upward, while the \texttt{Double64} curves continue to decrease over the range shown. At $h=10^{-6}$, the relative difference in $\mathsf J$ between \texttt{Vern9} and \texttt{Tsit5} in \texttt{Float64} is $4.76\times10^{-10}$, and between \texttt{Vern9} and \texttt{Vern8} in \texttt{Double64} it is $1.65\times10^{-23}$. The two extended-precision integrations still give $\epsilon_J\simeq6.83\times10^{-10}$ at this step because they use the same finite-difference approximation.

To choose the matching disk radius, we compare the numerical return after one primitive period with its linear approximation. For a section displacement $\boldsymbol d=\delta\boldsymbol v$ along the unit vector $\boldsymbol v$, the remainder is
\begin{equation}
 \boldsymbol R(\boldsymbol d)
 =\mathcal F(\boldsymbol z_\ast+\boldsymbol d)-\mathcal F(\boldsymbol z_\ast)-\mathsf J\boldsymbol d .
 \label{eq:FPO_linearization_error}
\end{equation}
Subtracting the unperturbed numerical return removes the closure residual of the reference orbit. We use the same Jacobian in all calculations. For each sampled direction, we define the absolute and relative errors as
\begin{equation}
 \epsilon_{\rm abs}(\delta)=\lVert\boldsymbol R(\boldsymbol d)\rVert_2,
 \qquad
 \epsilon_{\rm rel}(\delta)=\frac{\epsilon_{\rm abs}(\delta)}
 {\max\!\left\{\lVert\boldsymbol d\rVert_2,\lVert\mathsf J\boldsymbol d\rVert_2\right\}} .
 \label{eq:FPO_directional_relative_error}
\end{equation}
We sample directions near the stable and unstable eigendirections at several radii and require the relative error in the sampled directions to be below $1\%$. For the inner $\Oone$ branch at $\eta/M=-1.9117$, this gives the matching disk radius $\delta=1.13\times10^{-2}$ used in Table~\ref{tab:width}. In dimensionless section coordinates $(r,p_r)$, the largest sampled error occurs at the disk boundary in the direction $\boldsymbol v=(0.100550,-0.994932)^{\mathsf T}$.

\begin{figure}[!ht]
    \centering
    \includegraphics[width=\linewidth]{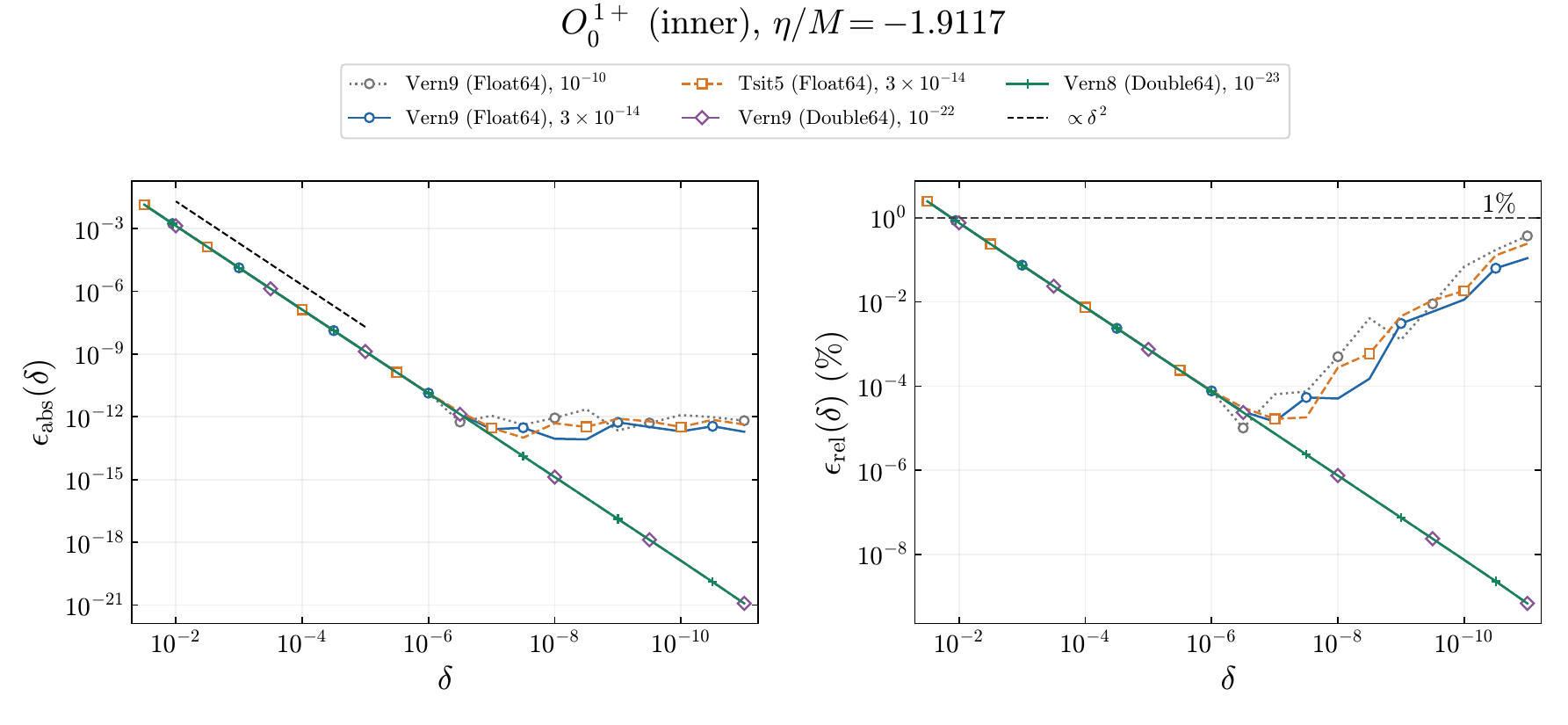}
    \caption{Linearization error after one primitive period for the inner $\Oone$ branch at $\eta/M=-1.9117$. All five integration settings use the direction with the largest sampled relative error at the adopted disk radius. The perturbation amplitude decreases to the right. Dashed lines indicate quadratic scaling of the absolute remainder (left) and the $1\%$ threshold for the relative error (right).}
    \label{fig:linearcheck}
\end{figure}

Figure~\ref{fig:linearcheck} varies the perturbation amplitude along this direction. At the adopted radius, all five integration settings give the same relative error to three significant figures, $\epsilon_{\rm rel}=0.855\%$. As the perturbation amplitude decreases, the absolute remainder decreases quadratically. A fit to the extended-precision \texttt{Vern9} data over $10^{-6}\leq\delta\leq10^{-3}$ gives a slope of $2.000$. At smaller amplitudes, the \texttt{Float64} remainder reaches a numerical floor of about $10^{-12}$. At these amplitudes, the normalization in Eq.~\eqref{eq:FPO_directional_relative_error} continues to decrease, so the relative error rises.

\begin{figure}[!ht]
    \centering
    \includegraphics[width=\linewidth]{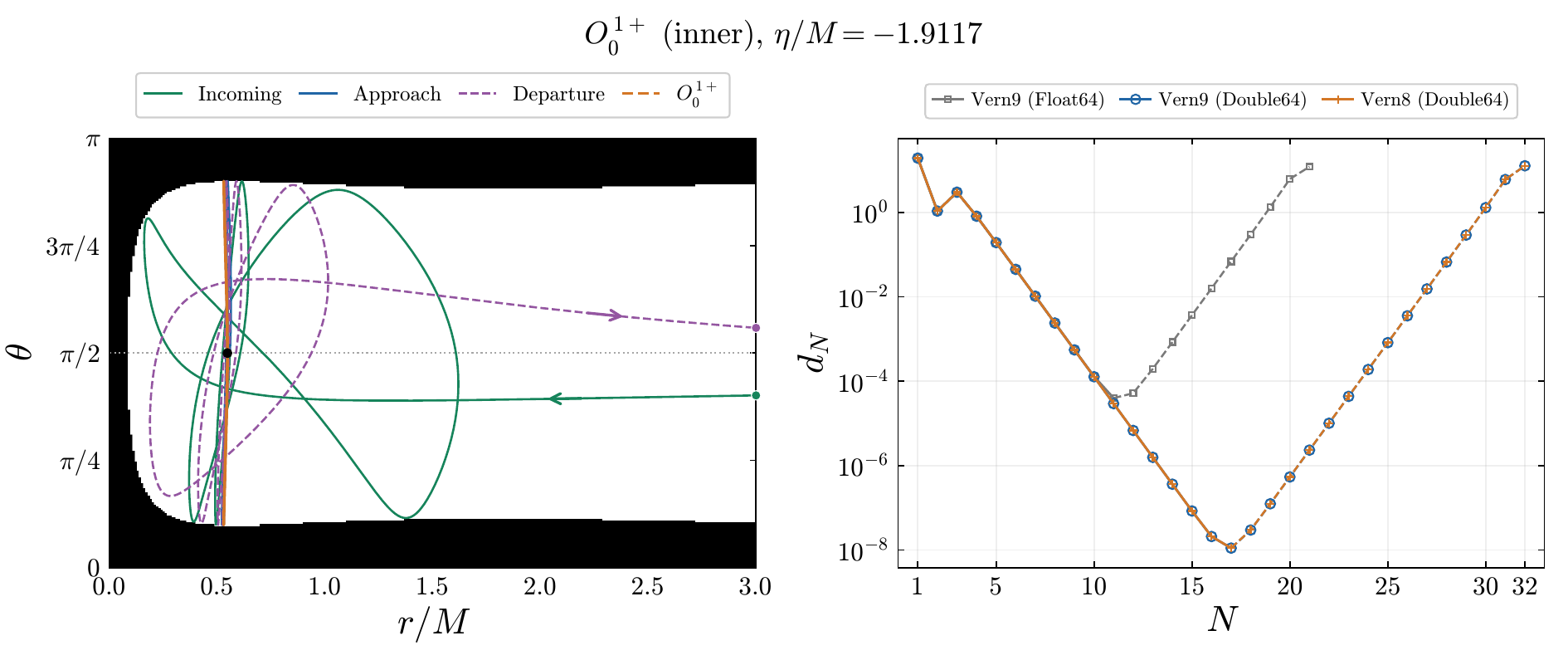}
    \caption{A ray launched from a fixed screen direction at $\theta_{\rm obs}=80^\circ$ approaches the inner $\Oone$ branch at $\eta/M=-1.9117$. The left panel shows the projection of the ray integrated with \texttt{Vern9} in \texttt{Double64} precision onto the $(r/M,\theta)$ plane, with the periodic orbit in orange. The right panel shows the distance from the section point to the fixed point at each oriented crossing, with dashed segments marking the part of each integration after the minimum distance is reached.}
    \label{fig:approach}
\end{figure}

Finally, we test how closely a ray launched in a fixed screen direction approaches this orbit. Numbering the first oriented crossing $N=1$, the distance from the section point to the fixed point at the $N$th crossing is
\begin{equation}
 d_N=\lVert\boldsymbol z_{N-1}-\boldsymbol z_\ast\rVert_2.
 \label{eq:FPO_section_distance}
\end{equation}
In Fig.~\ref{fig:approach}, the \texttt{Float64} integration reaches a minimum distance of $4.0\times10^{-5}$ at $N=11$. When the initial screen direction is retained in extended precision, both \texttt{Vern9} and \texttt{Vern8} reach $d_{17}\simeq1.1\times10^{-8}$, after which the distance grows gradually up to the last recorded crossing at $N=32$. The additional returns resolved in extended precision show how sensitive the closest approach is to the precision of the screen direction and the ray integration.

\FloatBarrier

\bibliographystyle{utphys}
\bibliography{reference}
\end{document}